\documentclass[11pt]{article}
\usepackage[utf8]{inputenc}
\usepackage[T1]{fontenc}
\usepackage{mathptmx}
\usepackage[margin=1in]{geometry}
\usepackage{amsmath,amssymb,amsthm}
\usepackage{graphicx,booktabs,xcolor,url}
\usepackage[authoryear,round]{natbib}
\usepackage[colorlinks=true,allcolors=blue!50!black]{hyperref}

\graphicspath{{./Figures/}}

\begin{document}

\title{QuakeMind: An MCP-Based Tool Ecosystem for Agent-Orchestrated Seismological Workflows}
\author{Chengping Chai$^{1,*}$, Youngkyu Kim$^{2}$, Avigyan Chatterjee$^{2}$, Derek Rose$^{1}$, Qingkai Kong$^{2}$,\\ Jason Randal Van Tuinen$^{2}$, Scott Stewart$^{1}$, Daniel Merl$^{2}$\\[4pt]
{\small $^1$Oak Ridge National Laboratory, Oak Ridge, Tennessee, USA}\\
{\small $^2$Lawrence Livermore National Laboratory, Livermore, California, USA}\\
{\small $^*$Corresponding author: chaic@ornl.gov}}
\date{December 2026}

\maketitle

\begin{abstract}
Recent advances in machine learning and automated seismic data processing have greatly improved our ability to extract insights from seismic data. However, constructing end-to-end workflows remains challenging, requiring users to coordinate heterogeneous software, convert data formats, manage intermediate products, and document processing choices. We present \texttt{QuakeMind}, an extensible Super Intelligence (SI) agent framework that enables end-to-end seismic-data analysis through natural-language prompts. \texttt{QuakeMind} combines workflow-specific Skills with a Model Context Protocol (MCP) server that provides structured access to established seismological tools, currently including \texttt{SeisBench} for phase picking, \texttt{PyOcto} and \texttt{GaMMA} for phase association, \texttt{NonLinLoc} for event location, \texttt{SourceSpec} for magnitude estimation, \texttt{SKHASH} for focal mechanisms, \texttt{GMProcess} for ground-motion metrics, \texttt{ObsPy} for data handling, and \texttt{GMT} for visualization. The framework organizes intermediate and final products in standardized run directories and records tool parameters, execution order, validation results, and generated artifacts to support workflow inspection and reproducibility. In this paper, we focus on demonstrating \texttt{QuakeMind}'s capability using two catalog-related workflows: U.S. Geological Survey (USGS) catalog retrieval and waveform-derived catalog generation. In a 24-hour example, \texttt{QuakeMind} retrieved \(1.68\,\mathrm{GB}\) of continuous waveform data from 45 stations, detected more than \(9{,}600\) phase arrivals, associated 26 candidate events, and relocated and estimated local magnitudes for 15 events. The framework also produced diagnostic figures, catalog comparisons, and a Hypertext Markup Language (HTML) report. A follow-up prompt enabled replacement of PhaseNet with EQTransformer, illustrating interactive comparison of alternative workflow components. Across requests spanning short to day-long data windows, token consumption increased modestly, whereas workflow runtime was primarily controlled by waveform downloading and phase picking. Five agent–model configurations recovered identical reference events from the same data but differed in token use, tool-call counts and recovered failures. \texttt{QuakeMind} lowers the technical barrier to applying established seismic-processing methods while providing an extensible and auditable foundation for SI-assisted seismological analysis. 
\end{abstract}

\section{Introduction}
Recent advances in large language models (LLMs) and agentic systems offer new opportunities for improving the productivity of researchers across disciplines. The capabilities of LLMs and associated agentic systems continue to advance rapidly. LLMs are increasingly used in scientific research as agents that can interpret natural-language goals, plan multistep analyses, invoke domain-specific software, inspect intermediate results, and revise their approach when needed. Rather than replacing established scientific methods, agentic workflows provide a flexible interface to them: a researcher can specify a high-level objective, while the agent coordinates data acquisition, preprocessing, model execution, quality control, visualization, and provenance recording. Their scientific value depends on reliable tool integration, transparent execution traces, reproducible outputs, and evaluation against domain-relevant physical or statistical criteria.

Prior work applying LLMs and agentic systems in seismology includes estimating earthquake intensity from social-media posts with an LLM \citep{mousavi_gemini_2025}; seismic hazard and risk assessment with an agentic system \citep{vemula_llm-agent_2026}; synthetic-seismogram generation \citep{ren_seismology_2025}; seismic-data reconstruction \citep{xu_seisevo_2026}; multi-agent frameworks for seismological reasoning \citep{liu_trace_2026}; and retrieval of seismic data from multiple data centers \citep{hill_tremors_2026}. Despite this progress, general-purpose agentic systems remain limited for seismological applications. They can download data, convert between formats, and run commonly used algorithms, but in our single-trial tests (see Examples) they did not reliably perform end-to-end seismic-data analysis or produce data-driven scientific reports (see Examples). In addition, their results may vary across runs: even with an identical prompt, an agent may generate different scripts or select different processing procedures. A dedicated scientific tool is therefore needed to extend agentic systems with standardized, reproducible seismological workflows. Such a tool should enable end-to-end data analysis, preserve intermediate products and processing provenance, and support the generation of reliable, data-driven reports.

Recent developments in data science have also provided seismologists with powerful tools for analyzing seismic data more efficiently and reliably. Across both broad seismological applications and routine seismic data processing, machine learning models have been developed to improve efficiency, identify patterns, and support new scientific insights. Phase picking and catalog construction are particularly mature and widely used applications. Deep-learning models for phase-arrival picking from seismic waveforms have achieved substantial performance improvements and are now part of the standard toolkit of many researchers. PhaseNet \citep{zhu_phasenet_2019}, EQTransformer \citep{mousavi_earthquake_2020}, EQCCT \citep{saad_eqcct_2023}, and other deep-learning models have been applied to continuous seismic data in diverse regions \citep{liu_rapid_2020, garcia_constructing_2026, park_machine-learning-based_2020, neves_complex_2024, chen_near_2024}. By automating the traditionally labor-intensive task of phase picking, these models enable rapid processing of continuous waveform data with substantially reduced human intervention \citep{zhu_quakeflow_2023}. Early applications to continuous seismic data showed that deep-learning pickers can be effectively integrated with established seismological algorithms for event detection and location \citep[e.g.,][]{liu_rapid_2020, zhu_quakeflow_2023}. Furthermore, transfer learning has demonstrated that model performance can be improved for new regions or observational scales by fine-tuning pretrained models using relatively small local datasets \citep{chai_using_2020, zhu_ustc-pickers_2023, niksejel_obstransformer_2024}. This capability substantially broadens the applicability of deep-learning methods in seismology.

Meanwhile, many established research and production codes continue to play important roles across a broad range of applications. For instance, in routine seismological processing, Hypoinverse \citep{klein_users_2002}, HypoDD \citep{waldhauser_double-difference_2000}, NonLinLoc \citep{lomax_probabilistic_2000}, SKHASH \citep{skoumal_skhash_2024}, and GMProcess \citep{thompson2024automated-ae8} are used in many operational and research workflows, and their combination with recently developed machine learning models enables powerful large-scale processing workflows. Despite these advances, deploying deep-learning models—particularly in combination with mature seismological algorithms—remains cumbersome. Students and researchers often must invest substantial time and effort in converting data formats, organizing intermediate products, and preparing algorithm-specific input files.

To leverage recent advances in agentic systems and address the challenges of integrating heterogeneous software into cohesive workflows, we developed \texttt{QuakeMind}, a framework that equips SI agents with domain-specific seismological expertise to enable end-to-end seismic-data analysis using established algorithms and tools. \texttt{QuakeMind} is designed to be compatible with multiple SI agents, allowing users to integrate the system with their preferred agentic platforms. Beyond its currently implemented tools and workflows, \texttt{QuakeMind} provides a flexible and extensible framework that enables users to incorporate additional tools, introduce new processing steps, and replace existing algorithms with alternatives. \texttt{QuakeMind} adopts a standardized file structure that facilitates the inspection and validation of intermediate results, supports workflow traceability and reproducibility, and enables reuse of outputs in subsequent analyses. Furthermore, \texttt{QuakeMind} automatically generates publication-quality figures and a comprehensive report, enabling users to efficiently visualize, evaluate, interpret, and communicate their results.

This paper is organized as follows. We start by introducing the core components of \texttt{QuakeMind}, followed by a description of the workflows currently implemented. We then present two examples, USGS catalog retrieval and waveform-derived catalog generation, to demonstrate \texttt{QuakeMind}'s capabilities and illustrate how users can interact with it to construct seismic catalogs and generate associated figures and reports. After that, we discuss several experiments conducted using \texttt{QuakeMind}, highlighting key findings, current limitations, and potential directions for future development. Finally, we summarize the main contributions and conclude the paper. 

\section{QuakeMind Architecture, Deployment, and Validation}
\begin{figure*} 
\centering
\includegraphics[width=.99\textwidth]{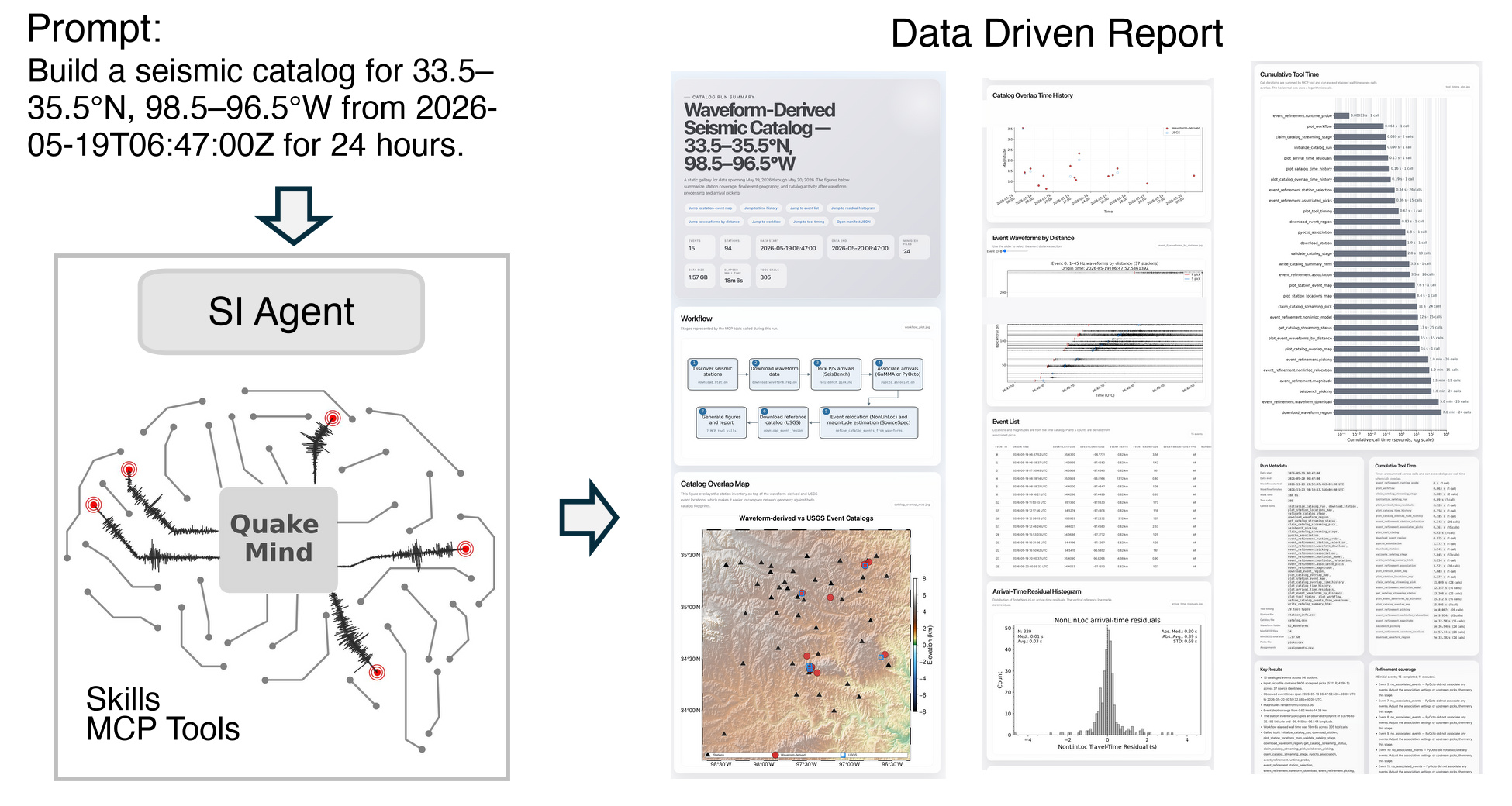}
\caption{Overview of \texttt{QuakeMind}, in which SI agents use Skills and MCP tools to execute seismological workflows and generate a data-driven report from a simple user prompt.}
\label{fig_overview}
\end{figure*}

\begin{figure*} 
\centering
\includegraphics[width=.99\textwidth]{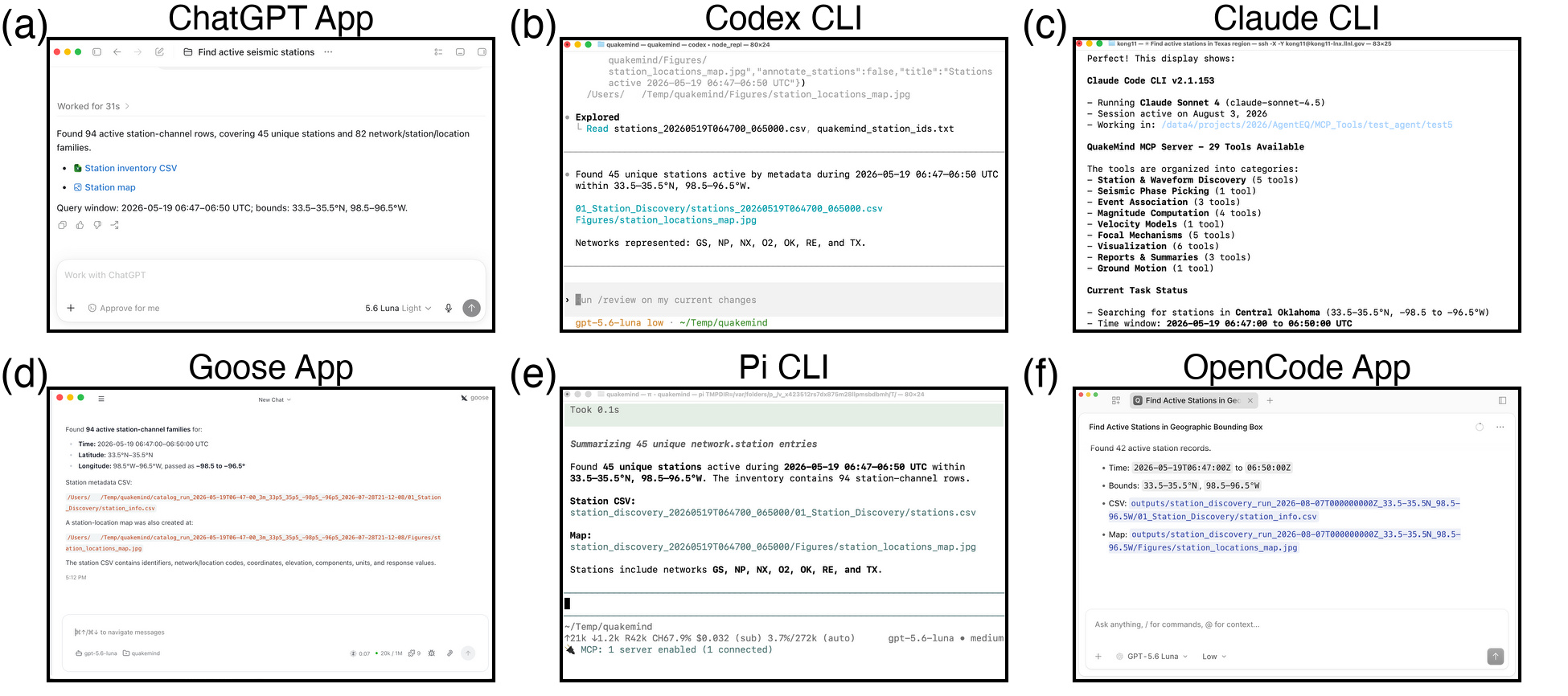}
\caption{Screenshots of six agentic systems using \texttt{QuakeMind}: (a) \texttt{ChatGPT} application, (b) \texttt{Codex} command-line interface (CLI), (c) \texttt{Claude CLI}, (d) \texttt{Goose} application, (e) \texttt{Pi CLI}, and (f) \texttt{OpenCode} application. Each system was given the same prompt: “Find stations active from 2026-05-19T06:47:00 to 06:50:00 within $33.5\text{–}35.5^\circ\mathrm{N}$ and $98.5\text{–}96.5^\circ\mathrm{W}$.”}
\label{fig_interface}
\end{figure*}

\texttt{QuakeMind} is an agentic framework that enables researchers and operators to execute seismological workflows through SI agents, using established scientific software to generate data-driven reports (Figure \ref{fig_overview}). It can be used with a range of popular agentic systems, including desktop applications such as \texttt{ChatGPT}, \texttt{Goose}, and \texttt{OpenCode}, and command-line interfaces (CLIs) such as \texttt{Codex CLI}, \texttt{Claude CLI}, and \texttt{Pi CLI}. Figure \ref{fig_interface} shows examples of different agentic systems using \texttt{QuakeMind}. \texttt{QuakeMind} can be installed locally and customized for individual use or deployed as a remote server that can be configured for use with many agentic systems and remote tool execution. \texttt{QuakeMind}'s core functionality is implemented through a Model Context Protocol (MCP; \citealp{anthropic_mcp_2024}) server and a set of Skills, as shown in the left part of Figure \ref{fig_workflow}a. The MCP server provides a standardized interface between SI agents and established seismological algorithms, allowing agents to access external tools and data through predefined scripts. A single MCP server can expose multiple tools, enabling an SI agent to select and invoke the appropriate tools in response to a user’s request. The standardized interface enables SI agents to execute workflow components in a controlled and repeatable manner. An MCP server supports communication between SI agents and external tools through either standard input/output (stdio) transport or Streamable Hypertext Transfer Protocol (HTTP). Stdio transport exchanges messages through standard input and output streams, whereas Streamable HTTP supports communication with web-based network services. Because Streamable HTTP is scalable and well suited for remote deployment, \texttt{QuakeMind} uses it as the default communication mechanism, while allowing users to configure stdio transport manually when needed. The MCP server exposes individual tools with structured inputs, outputs, and descriptions. Each tool performs a defined calculation using its specified inputs and returns the corresponding outputs. 

Skills complement the MCP server by providing workflow-specific guidance for SI agents. A Skill can include instructions, templates, reference materials, and scripts that define a particular analysis workflow. By integrating Skills with MCP tools, \texttt{QuakeMind} enables SI agents to execute complex seismological workflows from simple natural-language prompts, and improve workflow reliability, reusability, and reproducibility. Skills enable SI agents to coordinate MCP tools, computing resources, and users. A Skill typically consists of a required Markdown instruction file (\texttt{SKILL.md}) whose YAML Ain't Markup Language (YAML) front matter specifies the Skill name and description, followed by detailed step-by-step guidance. SI agents use the YAML metadata to discover, evaluate, and select the most appropriate Skill. Once selected, the agent consults the detailed Markdown instructions and any supporting materials to carry out the workflow.

\texttt{QuakeMind} provides installation utilities for supported agentic systems. The \texttt{QuakeMind} MCP server can be installed using the Python package installer, pip. Because each agentic system has its own conventions for installing Skills and configuring MCP servers, \texttt{QuakeMind} provides dedicated installation commands that automate these tasks and apply the required settings. For example, users can run \texttt{install-codex-skills} or \texttt{install-codex-plugin} to configure \texttt{QuakeMind} for the \texttt{ChatGPT} application or \texttt{Codex CLI}. Equivalent commands are available for \texttt{Claude}, \texttt{Pi}, \texttt{Goose}, and \texttt{OpenCode}. \texttt{QuakeMind}'s MCP server and installation utilities were implemented in Python 3. \texttt{QuakeMind} workflows can also use compiled scientific software, including NonLinLoc \citep{lomax_probabilistic_2000} and Generic Mapping Tools (GMT; \citealp{wessel_generic_2019}). Optional commands, such as \texttt{install-nonlinloc} and \texttt{install-gmt}, simplify installation of these external dependencies. After installation, users can start the \texttt{QuakeMind} MCP server by running \texttt{quakemind-server} in a terminal and then connect it to an SI agent.

In addition to its core functions, \texttt{QuakeMind} provides operational logging and testing. \texttt{QuakeMind} records MCP server lifecycle events, tool invocations, completion status, exceptions, and per-tool wall-clock durations in a rotating server log. The default configuration uses 10 MB log segments with five retained backups, bounding disk use (capped at 60 MB) while preserving recent execution provenance. This logging supports diagnosis of tool failures and separation of agent/runtime failures from scientific workflow failures. \texttt{QuakeMind} is also supported by an automated software test suite covering both the platform layer and its scientific workflows. Platform tests verify MCP server configuration, tool registration, logging, agent integration, and workflow-level timing and provenance records. Scientific workflow tests exercise the implemented tools, including catalog construction and refinement, visualization and summary-product generation, ground-motion processing, focal-mechanism utilities, and physics-based metrics calculation. These software tests verify interface behavior, input/output consistency, and reproducible run artifacts, while the agent benchmark experiments evaluate end-to-end autonomous workflow execution. Together, these capabilities support reliable operation, efficient debugging, and continued development of \texttt{QuakeMind}. They also provide an auditable foundation for interpreting end-to-end agent performance and scientific workflow results.

In a typical execution, a user expresses a scientific task in natural language, the agent selects the relevant \texttt{QuakeMind} Skill, and the Skill guides a sequence of MCP tool calls that produces persistent workflow artifacts and reports. The following section describes the scientific workflows currently implemented in \texttt{QuakeMind}.

\section{Scientific Workflows}

\begin{figure*} 
\centering
\includegraphics[width=.99\textwidth]{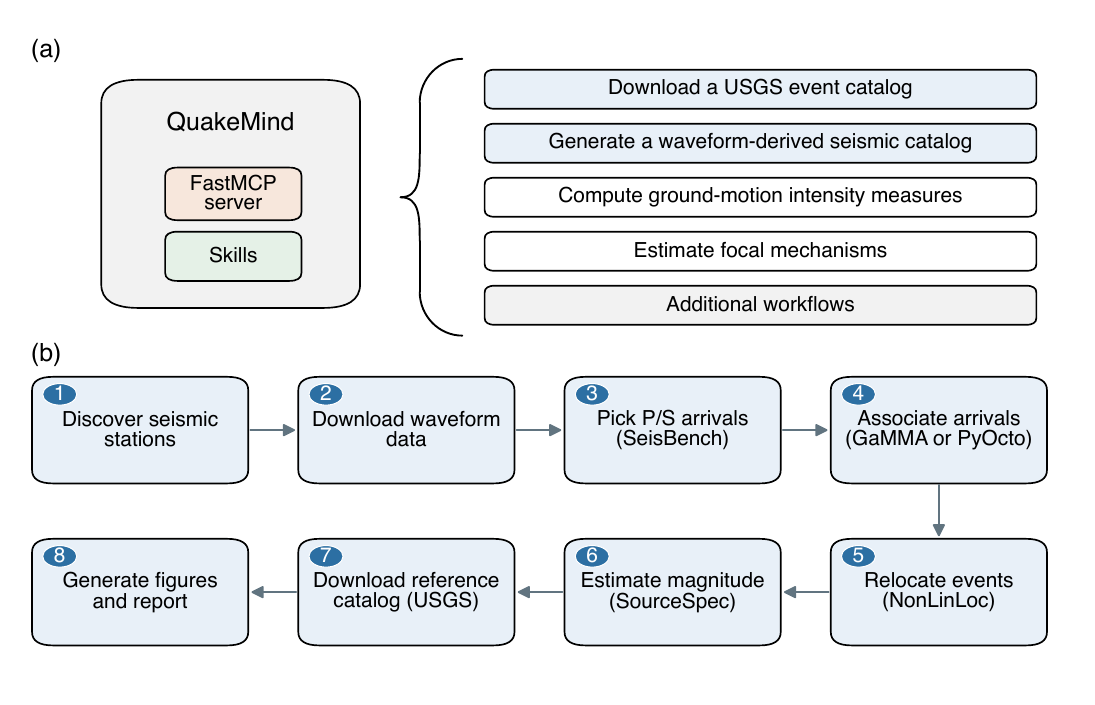}
\caption{Structure of \texttt{QuakeMind}: (a) its suite of supported workflows and (b) an end-to-end workflow for generating a waveform-derived seismic catalog.}
\label{fig_workflow}
\end{figure*}

\texttt{QuakeMind} is designed for extensibility, allowing new tools and workflows to be added with minimal effort. An MCP tool wraps a discrete scientific capability—such as downloading waveforms or picking seismic phases—and exposes it through the MCP server with structured inputs and outputs. A workflow is a higher-level, ordered analysis that combines multiple tools, together with Skill-based guidance, to transform initial user inputs into a scientific product such as an event catalog, ground-motion report, or focal-mechanism solution. New tools can therefore be incorporated into existing workflows, while new workflows can be constructed by composing available and newly added tools. MCP tools and Skills are implemented as independent components, and each tool includes detailed functional descriptions that facilitate reuse in future workflows. For example, \texttt{QuakeMind} provides MCP tools for downloading seismic station metadata, event information, and waveform data from EarthScope and U.S. Geological Survey (USGS) web services using ObsPy \citep{beyreuther_obspy_2010, krischer_obspy_2015, megies_obspy_2011}. These tools can also be invoked individually. Current \texttt{QuakeMind} workflows support downloading USGS catalogs, generating waveform-derived seismic catalogs, computing intensity measures from ground motion, and determining focal mechanisms for seismic events as shown in Figure \ref{fig_workflow}a. Each workflow combines specific MCP tools and Skills into an end-to-end analysis. In addition to seismological Skills, \texttt{QuakeMind} includes a Skill designed to reduce token and credit consumption by agentic systems. The following paragraphs briefly describe the implemented workflows; the Examples section focuses on the USGS catalog-download and waveform-derived catalog-generation workflows.

The catalog-related workflows comprise different numbers of processing steps. The USGS catalog-download workflow includes three main steps: downloading seismic station metadata, downloading the USGS event catalog, and generating visualizations and a report. The waveform-derived seismic catalog workflow comprises eight steps (Figure \ref{fig_workflow}b): (1) discovering seismic stations, (2) downloading waveform data, (3) picking P and S arrivals with \texttt{SeisBench} \citep{woollam_seisbenchtoolbox_2022}, (4) associating arrivals using \texttt{GaMMA} \citep{zhu_earthquake_2022} or \texttt{PyOcto} \citep{munchmeyer_pyocto_2024}, (5) relocating events with \texttt{NonLinLoc} \citep{lomax_probabilistic_2000}, (6) estimating event magnitude with \texttt{SourceSpec} \citep{satriano_sourcespec_2022}, (7) downloading a reference catalog from USGS and evaluating the derived catalog, and (8) generating figures and a report. For phase picking, \texttt{QuakeMind} currently provides access to the \texttt{SeisBench} implementations of PhaseNet \citep{zhu_phasenet_2019} and EQTransformer \citep{mousavi_earthquake_2020}. Each processing step may invoke one or more MCP tools. To reduce communication overhead between tools, many MCP tools use filenames or directory paths as input and output parameters. For example, the phase-picking tool requires input waveform file or directory paths and an output filename. In addition to these required parameters, it provides optional arguments that allow users to select a picker model, adjust the phase-picking probability threshold, and modify filter-frequency settings. A list of default parameters is provided along with the Skill files. Users can specify these options directly in their prompts. To facilitate result validation and reproducibility, the input and output parameters of each MCP tool are recorded in an output file. In addition to the primary processing tools, auxiliary MCP tools organize and store intermediate results in a structured manner. 

\begin{figure*} 
\centering
\includegraphics[width=.99\textwidth]{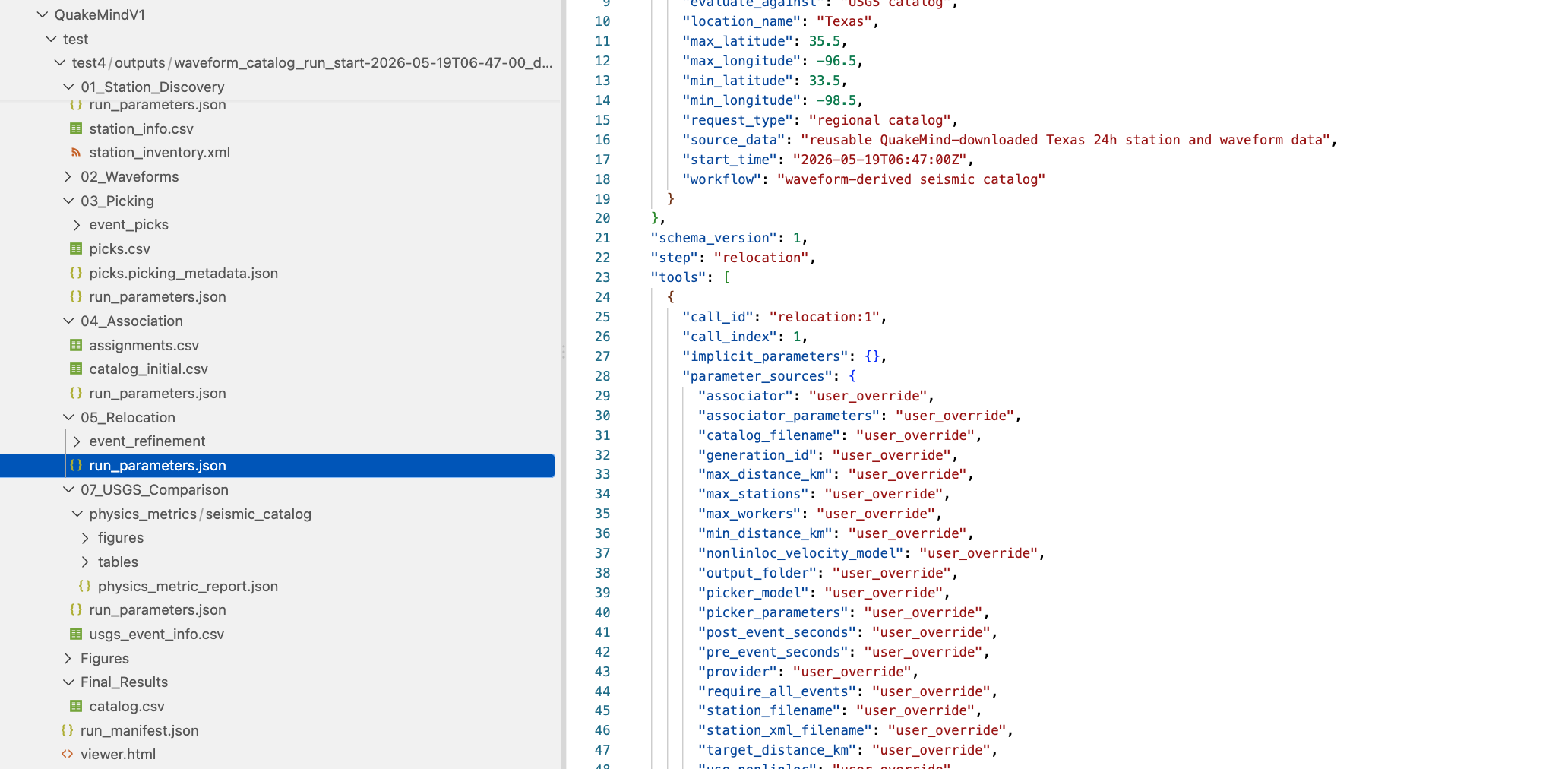}
\caption{Example output-file structure for the catalog-related workflows. A JSON file records the parameters for each step; the example shows parameters used for NonLinLoc relocation.}
\label{fig_output}
\end{figure*}

Catalog-related workflows are implemented as Skills that define processing steps, output-file structures, filename conventions, validation criteria, and retry policies. For example, the waveform-derived catalog-generation Skill provides a workflow for producing local seismic catalogs from either user-specified spatial and temporal windows or locally available MiniSEED data. Each execution is initialized in a dedicated run directory containing standardized subdirectories for station metadata, waveforms, phase picks, event association, relocation, magnitude estimation, USGS comparisons, figures, and final results. This structure preserves intermediate products, facilitating reproducible and auditable processing. An example of the organized structure is shown in Figure \ref{fig_output}. For requests of one hour or less, waveform data from all available stations are stored in a single file. Longer requests are partitioned into waveform chunks of approximately one hour (the chunk length can be adjusted). Phase arrivals are detected by default with \texttt{SeisBench}’s implementation of PhaseNet, with EQTransformer available as an alternative. To reduce workflow runtime, phase picking is applied after each waveform chunk is downloaded. Picks are then associated into events using \texttt{PyOcto} by default or \texttt{GaMMA} as an alternative. After association, preliminary events may lie near the boundary of the initial download region, where station coverage may be insufficient for accurate locations. \texttt{QuakeMind} therefore downloads event-centered waveforms to refine locations with \texttt{NonLinLoc} and estimate local magnitudes with \texttt{SourceSpec}. By default, event refinement is parallelized across four workers. The number of workers can be adjusted as needed. Within each event-centered refinement, picks are re-associated, and a preliminary event is retained only if re-association recovers an event; otherwise it is excluded from the final catalog. By default, waveforms are retrieved from stations within $250\,\mathrm{km}$ of the preliminary event location, although this distance can be adjusted to reduce edge effects. When the software is available, \texttt{NonLinLoc} automatically performs probabilistic relocation of preliminary event locations. \texttt{SourceSpec} then estimates local magnitudes from station-level waveform-amplitude measurements, which are incorporated into the final catalog. The workflow also separates associated picks by event and generates waveform–distance plots to support waveform quality control and magnitude assessment.

By default, \texttt{QuakeMind} retrieves a USGS reference catalog covering the same spatial and temporal extent as the study domain. It then invokes an MCP-based validation tool to evaluate the waveform-derived catalog against the reference catalog using quantitative metrics, including precision, recall, F1 score, and origin-time, location and magnitude errors for matched events. Events are matched one-to-one using tolerances of 15~s in origin time and 20~km in horizontal distance. The tool also generates spatial and temporal visualizations to facilitate comparison between the two catalogs. If external comparison is not requested, the workflow instead produces station–event distribution maps and catalog time-history plots. Final outputs include a magnitude-enriched catalog, diagnostic and summary figures, a machine-readable manifest, and an interactive HTML report. To ensure traceability and validation, each MCP tool invocation records its input parameters, output paths, and execution order in step-specific JavaScript Object Notation (JSON) files. Intermediate and final artifacts are validated after every processing stage for existence, readability, parseability, and conformity with the prescribed directory structure. Failed stages are retried once using the same inputs and output paths; if the retry fails, downstream processing is halted. The final manifest records tool timings, workflow duration, selected models and parameters, validation outcomes, and all generated artifacts, facilitating reproducibility and result inspection.

In addition to the catalog-related workflows, \texttt{QuakeMind} provides a focal-mechanism workflow for selected earthquakes that uses P-wave first-motion data for seismic focal-mechanism inversion. It uses event information, waveforms, and station metadata to construct short vertical-component waveform windows around P-wave arrivals. Arrival times can be supplied by a phase picker or calculated from a user-provided one-dimensional P-wave velocity model. A dedicated Skill coordinates window preparation, polarity prediction with the default Nevada-specific polarity classifier \citep{chatterjee_deep_2025}, and filtering of usable predictions based on polarity labels, probability thresholds, and weights. The selected polarities are assembled with a velocity model and inversion settings for \texttt{SKHASH} \citep{skoumal_skhash_2024} to estimate focal-mechanism solutions. The workflow produces focal-mechanism solutions and quality indicators, along with beachball plots and an HTML viewer. Saved polarity predictions, inversion inputs, and control files allow users to inspect the data selections and settings underlying each reported solution.

Similarly, \texttt{QuakeMind}'s ground-motion intensity-measure workflow uses \texttt{GMProcess} \citep{thompson2024automated-ae8} to derive peak ground acceleration (PGA), peak ground velocity (PGV), pseudo-spectral acceleration (PSA), and other ground-motion metrics from event recordings. Processing can be initiated with an event ID, which triggers data retrieval. Alternatively, when a request specifies time, location, or magnitude constraints, the agent searches for candidate earthquakes and resolves the event selection with the user when needed. Users may also supply local MiniSEED files with corresponding StationXML and event metadata, bypassing waveform download. The associated Skill coordinates workspace initialization, data assembly, waveform processing and quality control, metric calculation, and export through the standard \texttt{GMProcess} command-line procedure. It retains the resulting \texttt{GMProcess} workspace, metric tables, failure records, and diagnostic outputs alongside \texttt{QuakeMind}'s command logs and report. These outputs allow users to examine the calculated shaking measures, processing history, and records excluded during quality control.


\section{Examples}

We present two functional examples using the \texttt{ChatGPT} application. The first uses the Skill for downloading a USGS event catalog, whereas the second applies the waveform-derived seismic-catalog generation Skill. 

\subsection{Download USGS Event Catalog}

\begin{figure*}
\centering
\includegraphics[width=.95\textwidth]{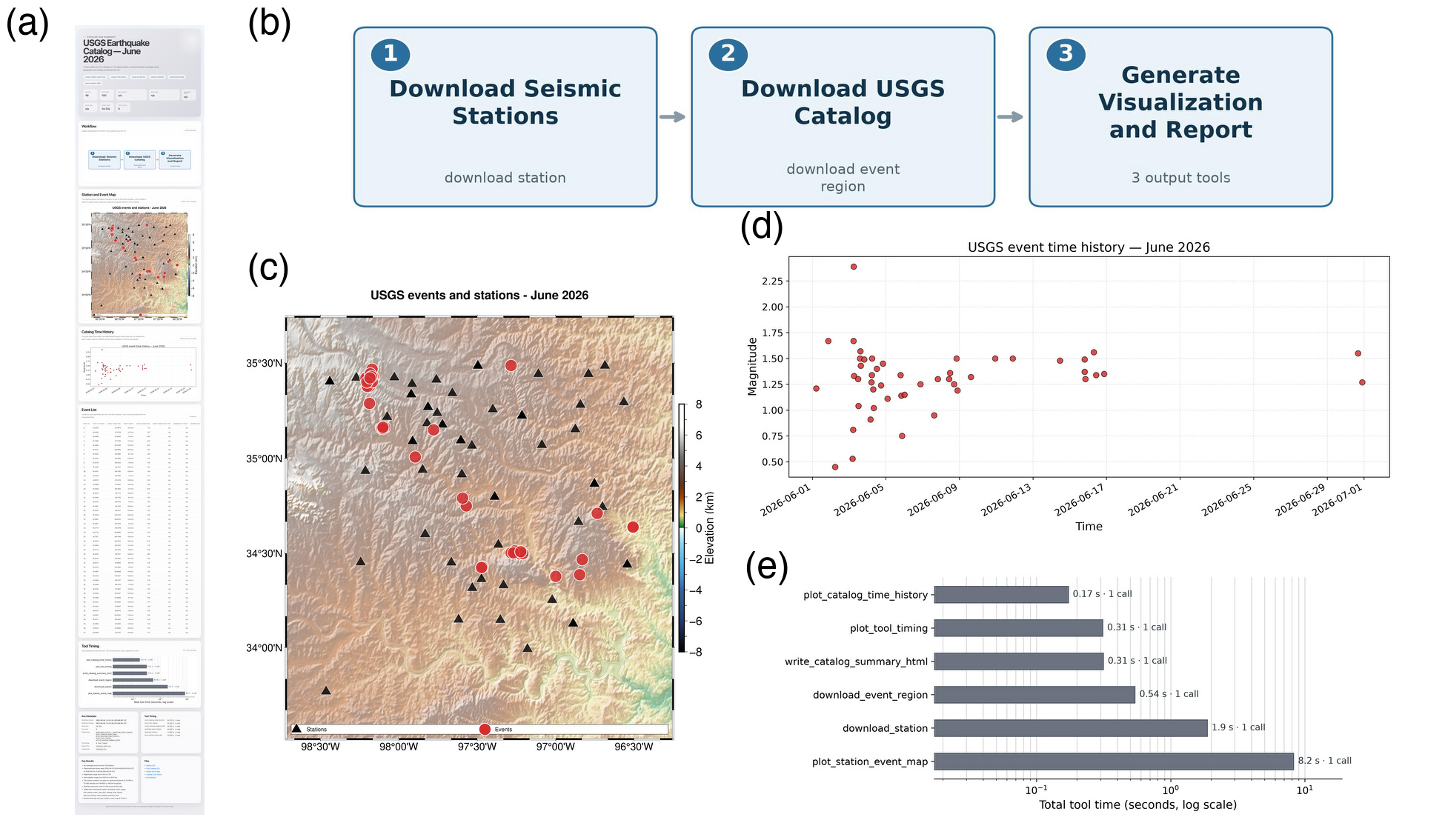}
\caption{Example data-driven report generated by \texttt{QuakeMind} for a USGS event-catalog download workflow. (a) Screenshot of the complete HTML report. (b) Diagram of the workflow steps. (c) Map of station and event locations. (d) Time history of seismic events in the downloaded catalog. (e) Execution time for each MCP tool.}
\label{fig_example_one}
\end{figure*}

Downloading a USGS seismic event catalog is a relatively simple task. It requires a geographic bounding box, specified by minimum and maximum latitude and longitude, and a time range defining the events of interest. We provided \texttt{ChatGPT} application with the following prompt: ``Download a USGS catalog for 33.5--35.5$^\circ$N and 98.5--96.5$^\circ$W during June 2026.'' The workflow completed successfully, retrieving 48 seismic events and metadata for 100 station channels in the target region. \texttt{QuakeMind} generated an HTML report (Figure \ref{fig_example_one}) and saved the seismic event catalog as a comma-separated values (CSV) file. The report includes a workflow diagram (Figure \ref{fig_example_one}b), a station and event map (Figure \ref{fig_example_one}c), an event time-history plot (Figure \ref{fig_example_one}d), a tool-runtime plot (Figure \ref{fig_example_one}e), an event list, key findings, and links to all generated files. The USGS catalog-download workflow comprises three primary stages: (1) station discovery, (2) retrieval of the event catalog from USGS, and (3) generation of figures and the summary report. The station and event map is produced using GMT, with topography shown in the background when GMT is available. If GMT is unavailable, \texttt{QuakeMind} generates a simplified map without the elevation background. Among the MCP tools used in this workflow, station-metadata retrieval and station/event-map generation require the longest execution times.

In a single trial without \texttt{QuakeMind}, an SI agent can still download a USGS event catalog and save it as a CSV file, but outputs may vary in format and may omit supporting information. In contrast, \texttt{QuakeMind} provides standardized output with the event catalog, matching station metadata, a station-event map, an event time-history plot, a run manifest, and an interactive HTML summary report.

\subsection{Generate Waveform-Derived Catalog}

\begin{figure*} 
\centering
\includegraphics[width=.95\textwidth]{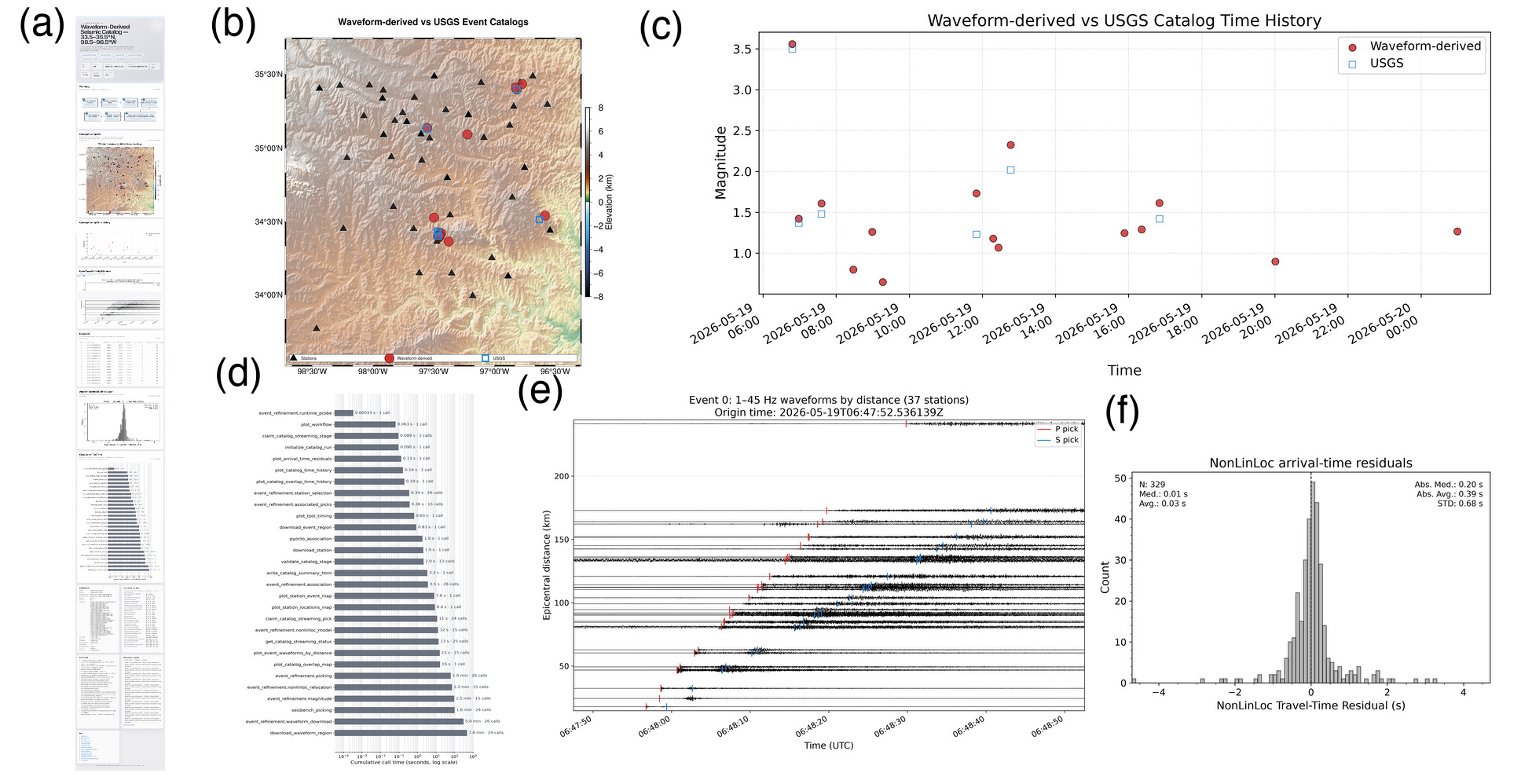}
\caption{Example data-driven report generated by \texttt{QuakeMind} for the waveform-derived seismic-catalog workflow. (a) Screenshot of the HTML report. (b) Station and event map. (c) Event time history. (d) Tool-runtime statistics. (e) Waveform--distance record section for an individual event. (f) Histogram of NonLinLoc travel-time residuals.}
\label{fig_example_two}
\end{figure*}

Generating a waveform-derived seismic catalog involves eight processing stages, defined in the associated Skill, from station discovery through generation of figures and a final HTML report. We prompted \texttt{QuakeMind} through the \texttt{ChatGPT} application: “Build a seismic catalog for $33.5\text{–}35.5^\circ\mathrm{N}$, $98.5\text{–}96.5^\circ\mathrm{W}$ from 2026-05-19T06:47:00Z for 24 hours.” The workflow completed successfully in 24.5 minutes on a 2021 MacBook Pro laptop computer (Apple M1 Max, 64 GB memory; Figure \ref{fig_example_two}). \texttt{QuakeMind} downloaded 24 hourly MiniSEED files from 45 stations, totaling $1.68\,\mathrm{GB}$. PhaseNet detected 9,606 P- and S-wave arrivals, which \texttt{PyOcto} associated into 26 preliminary events. Of these, 15 events were subsequently relocated with \texttt{NonLinLoc} and assigned local magnitudes using \texttt{SourceSpec}; the remaining 11 were excluded because re-association of event-centered picks did not recover an event. The resulting local magnitudes ranged from $M_L\,0.6$ to $3.6$. For the same spatial and temporal window, the USGS catalog contained six events with magnitudes between $1.2$ and $3.5$. \texttt{QuakeMind} generated an HTML report containing a workflow diagram, a station--event map (Figure \ref{fig_example_two}b), an event time-history plot (Figure \ref{fig_example_two}c), tool-runtime statistics (Figure \ref{fig_example_two}d), waveform--distance records for individual events (Figure \ref{fig_example_two}e), and a histogram of NonLinLoc travel-time residuals (Figure \ref{fig_example_two}f). The report also includes an event table, key findings and statistics, a summary of tool runtimes and invocation counts, and links to all generated files. The SI agent issued 136 MCP tool calls spanning 21 distinct \texttt{QuakeMind} tools; most were repeated for each of the 24 hourly waveform chunks (download, phase picking, and streaming bookkeeping) or for each final event (waveform--distance plots). The event-refinement tool additionally logged 165 internal sub-steps (station selection, event-centered waveform download, picking, association, relocation, and magnitude estimation for each candidate event). Data retrieval was the most time-consuming component: downloading continuous waveform data required approximately 11 minutes, while downloading event-centered waveforms required an accumulated 6 minutes across four parallel workers.

\begin{figure*} 
\centering
\includegraphics[width=.95\textwidth]{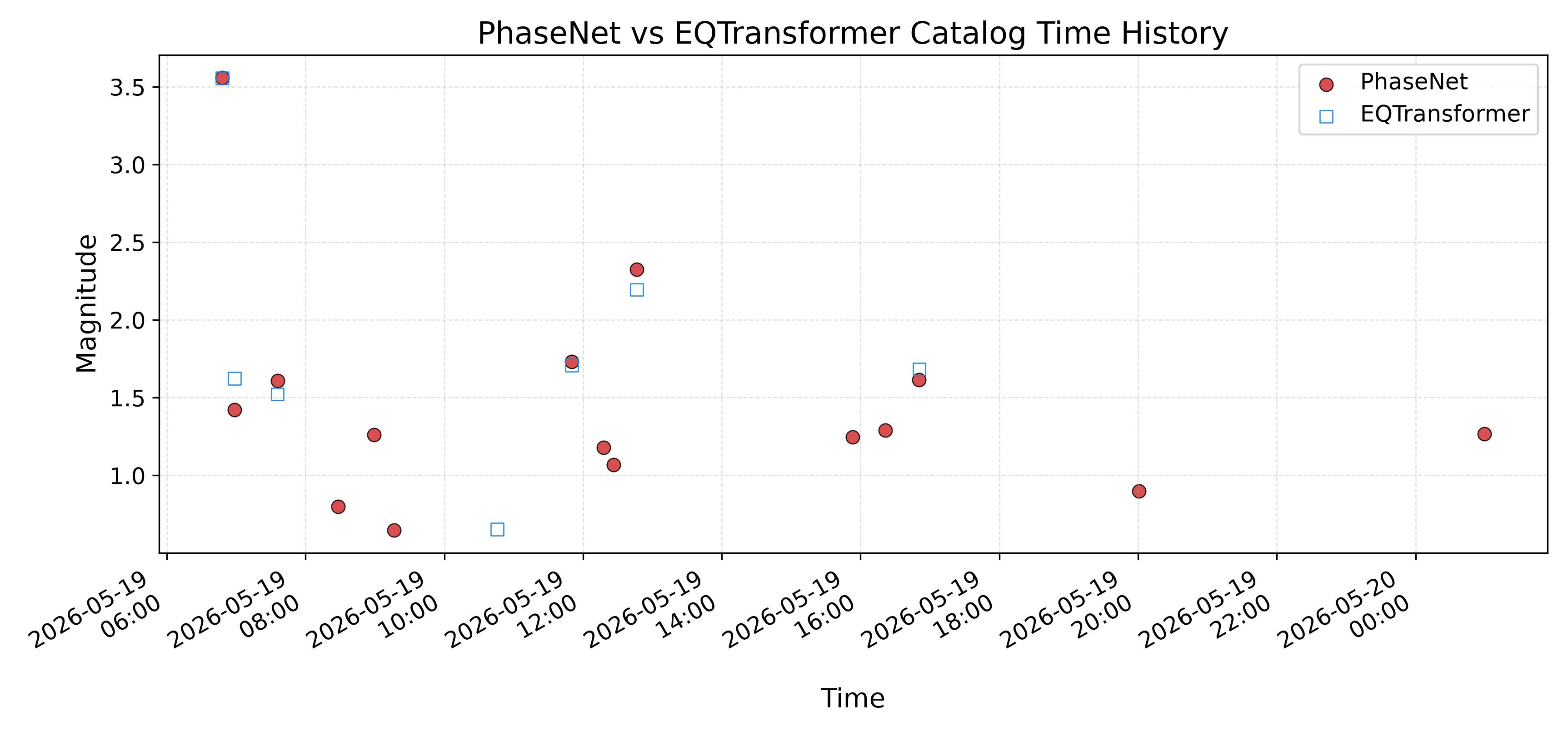}
\caption{Comparison of event catalogs derived from the same 24-hour dataset using PhaseNet and EQTransformer (probability threshold 0.3).}
\label{fig_picker_comparison}
\end{figure*}

We then submitted a follow-up request: ``Use EQTransformer and compare the results.'' The SI agent reused the previously downloaded continuous waveforms and station metadata in place, rerunning the catalog-generation workflow with EQTransformer for phase picking instead of PhaseNet; this rerun completed in 8.6 minutes, of which phase picking accounted for 4.0 minutes (see Video S1). The EQTransformer run produced 395 phase picks (193 P and 202 S), compared with 9,606 picks (5,311 P and 4,295 S) from PhaseNet at the same probability threshold of 0.3. These picks were associated into seven events, all of which were retained after refinement, compared with 26 associated and 15 refined events for PhaseNet. Using the same one-to-one matching tolerances as for the USGS comparison, six of the seven EQTransformer events matched PhaseNet-derived events, with a median intercatalog location difference of 1.8 km and a median origin-time difference of 0.25 s. The seventh EQTransformer event ($M_L\,0.7$) lay within 0.5 s and 10 km of a PhaseNet preliminary event that was excluded during refinement. Magnitude differences between the matched events were small (median $|\Delta M| = 0.08$, maximum 0.20; Figure \ref{fig_picker_comparison}).

Relative to the six-event USGS reference catalog (one-to-one matching, 15 s and 20 km tolerances), both pickers recovered all six events, giving a recall of 1.0 for each. Precision differed because of the number of additional events: PhaseNet yielded 15 events (6 true positives, 9 unmatched), giving a precision of 0.40 and an F1 score of 0.57, whereas EQTransformer yielded 7 events (6 true positives, 1 unmatched), giving a precision of 0.86 and an F1 score of 0.92. For matched events, the median horizontal location error relative to USGS was 3.2 km for PhaseNet and 2.0 km for EQTransformer, and the median absolute magnitude difference was 0.16 and 0.21, respectively. The USGS catalog is not a complete ground truth for small events, so the unmatched events are not necessarily false detections; the precision values should be read as agreement with the reference catalog, and the lower precision of PhaseNet in part reflects its greater sensitivity to small events. A systematic comparison of picker performance is beyond the scope of this study and requires further investigation with independent reference data.

In a single trial without \texttt{QuakeMind}, an SI agent given the same prompt downloaded an existing USGS event catalog rather than generating a waveform-derived catalog. When provided with a more detailed prompt specifying the required workflow, the agent could download waveforms, detect phase arrivals, and associate picks into events, but it could not reliably relocate events, estimate event magnitudes, or produce a comprehensive and reliable final report. \texttt{QuakeMind} organizes this process into a standardized workflow while allowing users to invoke individual tools or select workflow stages as needed. 

\begin{figure} 
\centering
\includegraphics[width=.8\textwidth]{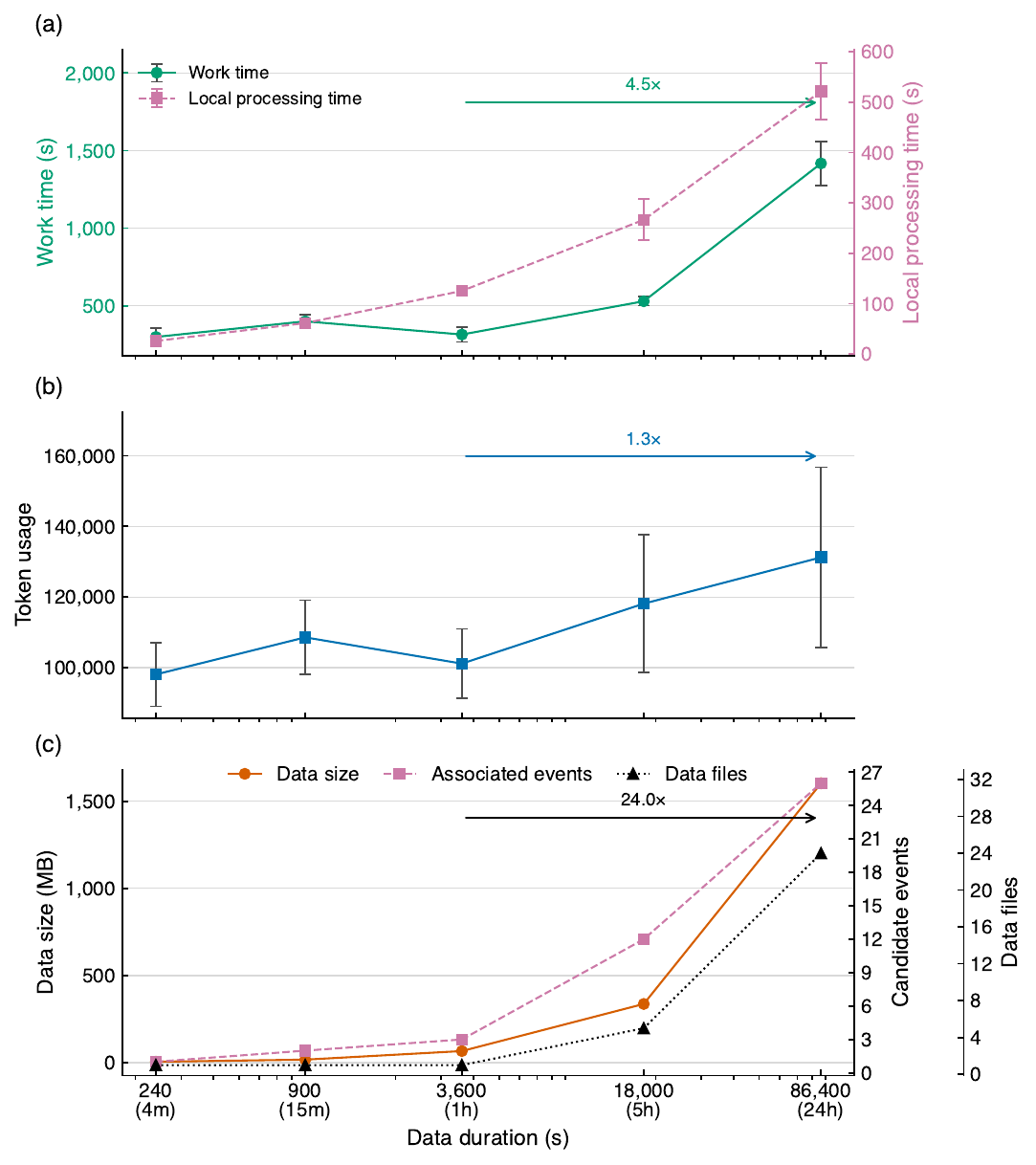}
\caption{Token consumption, waveform-data volume, end-to-end workflow runtime, and local processing time as functions of requested waveform duration. Symbols show means and error bars show one standard deviation over five repeated runs.}
\label{fig_token}
\end{figure}

\begin{figure} 
\centering
\includegraphics[width=.8\textwidth]{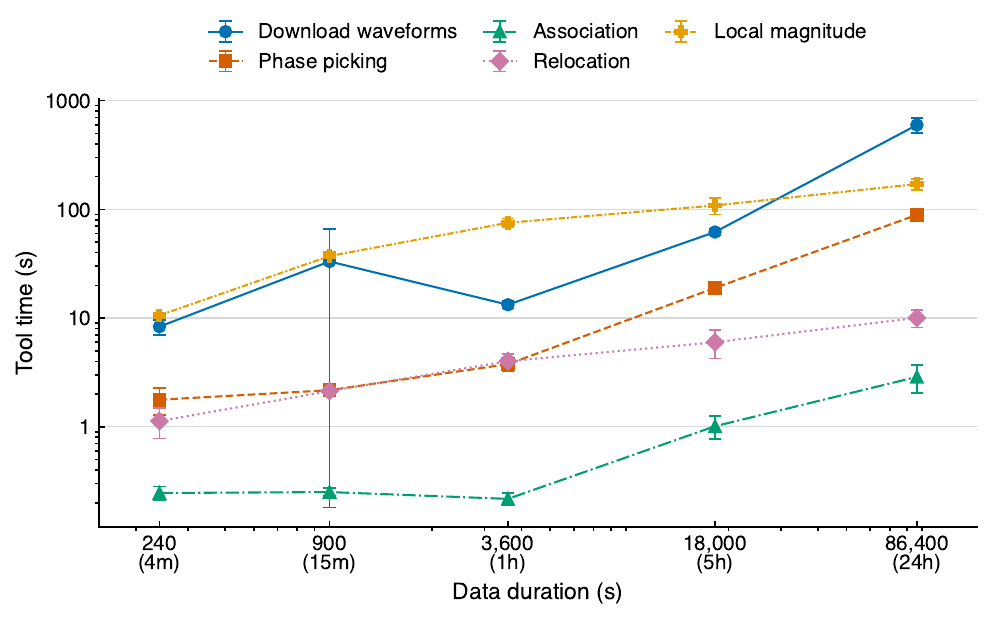}
\caption{Mean runtime of selected MCP tools as a function of requested waveform duration. Error bars show one standard deviation over five repeated runs.}
\label{fig_timing}
\end{figure}

Because seismic-data requests may cover substantially different time windows, we evaluated how the waveform-derived catalog-generation workflow responds to increasing data duration. We submitted otherwise identical prompts for 4-minute, 15-minute, 1-hour, 5-hour, and 24-hour data durations, with each configuration repeated five times using Codex CLI (GPT-5.6 Luna at medium reasoning effort) on a GPU-equipped Linux system. Figure \ref{fig_token} summarizes the resulting token usage, waveform-data volume, total workflow runtime, and local processing time. Between the 1-hour and 24-hour cases, waveform volume increased from $67$ MB to $1.68$ GB ($24\times$), whereas mean workflow runtime increased from $316$ s to $1{,}417$ s ($4.5\times$), mean local processing time increased from $125$ s to $521$ s ($4.2\times$), and mean token usage increased from $101{,}124$ to $131{,}225$ tokens ($1.3\times$). The weaker scaling of total runtime and token consumption relative to waveform volume indicates that fixed orchestration, validation, and reporting costs contribute substantially to the overall workflow. The runtime contributions of individual MCP tools differed across durations (Figure \ref{fig_timing}). Waveform downloading and phase picking showed the strongest duration dependence: their mean runtimes increased from $13$ to $598$ s and from $4$ to $89$ s, respectively, between the 1-hour and 24-hour cases. Association also increased from $0.2$ to $2.9$ s. In contrast, relocation and local-magnitude estimation increased more moderately, from $4$ to $10$ s and from $75$ to $171$ s, respectively. These differences reflect the distinct dependencies of the workflow stages: waveform downloading and phase picking operate directly on continuous data, whereas relocation and magnitude estimation depend more strongly on the number and characteristics of the detected events.

We further evaluated five agent--model configurations using station metadata and continuous waveform data from a 24-hour period beginning at 2026-05-19T06:47:00Z, covering the region $33.5^\circ$--$35.5^\circ\mathrm{N}$ and $98.5^\circ$--$96.5^\circ\mathrm{W}$. These experiments required the agents to automatically select an appropriate velocity model based on the study region.

To ensure a fair and reproducible comparison, each independent run was provided with the same read-only station metadata file containing 45 stations and an identical set of continuous waveforms in MiniSEED format, both downloaded in advance and stored locally. This design eliminated variability in the initial continuous-waveform and station-metadata downloads. Furthermore, agents were explicitly prohibited from accessing, inspecting, or reusing products generated by previous runs, preventing them from bypassing processing steps by copying existing results. A run was considered scientifically complete only if it successfully generated seismic phase picks, event associations, a final earthquake catalog, a processing report, and quantitative validation metrics based on comparison with the USGS reference catalog covering the same spatial and temporal extent. The resulting catalogs were evaluated using one-to-one event matching with tolerances of 15 s in origin time and 20 km in horizontal distance.

We evaluated Claude Sonnet 4.6 (medium effort) run in Claude CLI, and GPT-5.6 Terra (medium) and GPT-5.6 Luna (medium, high, and extra-high reasoning effort) run in Codex CLI, yielding five agent--model configurations. Each was executed three times with an identical prompt, giving 15 independent runs. Table \ref{tab:agents_run_comparison} summarizes the operational performance and catalog validation metrics for these experiments.

All five configurations completed the end-to-end workflow in all three repeated runs (15 of 15), consistently producing 9,610 phase picks and 26 associated events, refining these to 15 final event candidates, and recovering all six earthquakes in the USGS reference catalog. Consequently, catalog recall was 1.0 and precision was 0.40 (F1 = 0.57) for every run. The median absolute origin-time error, median horizontal location error, and median absolute magnitude error for matched events were likewise identical across configurations, at 0.62 s, 3.19 km, and 0.16 magnitude units, respectively.

Operational differences among configurations were more pronounced than differences in catalog quality. Mean session duration was 29.4 min for Claude Sonnet 4.6, 29.3 min for GPT-5.6 Terra, 27.0 min for GPT-5.6 Luna medium, 32.7 min for Luna high, and 31.2 min for Luna extra high; the corresponding mean local processing times were 19.5, 20.0, 20.7, 25.5, and 25.2 min. The higher means for the two higher-effort Luna settings were driven largely by one slow run each (37.1 and 36.3 min), in which event-centered waveform download took 615 and 665 s rather than the 300--330 s typical of the other runs, suggesting network-related variability rather than systematically slower agent behavior. The mean number of tool calls per run ranged from 124 (Claude Sonnet 4.6) to 157 (Luna high and extra high). All tool failures were recovered by retry, with no unrecovered failures in any run; the mean number of retried failures per run ranged from 0.3 (Terra) to 7.3 (Claude Sonnet 4.6). Token consumption, excluding input cache-read tokens, ranged from a mean of 0.134 million (Luna medium) to 0.283 million (Claude Sonnet 4.6) per run. 

The scientific outputs showed no run-to-run variation. Examination of the execution records showed that every run selected the central U.S. velocity model \citep{herrmann_computer_2013} and used the MCP-tool default event-centered waveform window of 20~s before and 120~s after each event. Because neither parameter was specified in the workflow Skills, this agreement indicates that, for this dataset, the tool defaults and schema descriptions were sufficient to guide all five configurations to the same processing choices. The refinement stage was likewise effectively deterministic: the same defaults applied to the same data produced the same median origin-time, location, and magnitude errors in all 15 runs, to the precision reported in Table~\ref{tab:agents_run_comparison}. The variability among runs was confined to the orchestration path: the number of tool calls, retried failures, and elapsed time.

\begin{table}[t]
\caption{Operational and scientific validation metrics for the agent--model benchmark, grouped by model configuration (model name followed by reasoning effort). Each configuration was evaluated in three independent runs; the three lines in each cell correspond to runs 1--3, in order. \textbf{Picks} is the number of P- and S-wave phase arrivals detected by the phase picker; \textbf{Assoc.} is the number of preliminary events obtained by associating those picks. \textbf{Tokens} is the number of model tokens consumed per run, in millions (M), excluding input cache-read tokens. \textbf{Local} is the local processing time recorded by the workflow, in minutes, and \textbf{Session} is the total agent session duration, in minutes. \textbf{Tools} is the number of MCP tool calls made by the agent, \textbf{Retried} is the number of failed tool calls that were subsequently recovered by retrying, and \textbf{Unrecov.} is the number of failed tool calls that were not recovered. \textbf{Pred} is the number of events in the final catalog (predicted events); \textbf{TP} (true positives) is the number of those events matched to a USGS reference event, \textbf{FP} (false positives) is the number of unmatched predicted events, and \textbf{FN} (false negatives) is the number of reference events not recovered. Matching was one-to-one with tolerances of 15 s in origin time and 20 km in horizontal distance, relative to the USGS catalog for the same region and time window. For matched events, $|\Delta t|$ is the median absolute origin-time error (s), $\Delta h$ is the median horizontal epicentral-location error (km), and $|\Delta M|$ is the median absolute magnitude error (magnitude units).}
\label{tab:agents_run_comparison}
\centering
\small
\resizebox{\textwidth}{!}{%
\begin{tabular}{lcccccc}
\toprule
\textbf{Model} & \shortstack[c]{\textbf{Picks}\\\textbf{/ Assoc.}} & \shortstack[c]{\textbf{Tokens}\\\textbf{/ Local}\\\textbf{(M / min)}} & \shortstack[c]{\textbf{Session}\\\textbf{(min)}} & \shortstack[c]{\textbf{Tools / Retried}\\\textbf{/ Unrecov.}} & \textbf{Pred / TP / FP / FN} & \shortstack[c]{\textbf{$|\Delta t|$ / $\Delta h$}\\\textbf{/ $|\Delta M|$}\\\textbf{(s / km / mag)}} \\
\midrule
Claude Sonnet 4.6 medium & \shortstack[c]{9{,}610 / 26\\9{,}610 / 26\\9{,}610 / 26} & \shortstack[c]{0.270 / 19.72\\0.305 / 19.60\\0.273 / 19.08} & \shortstack[c]{29.20\\30.81\\28.32} & \shortstack[c]{120 / 4 / 0\\133 / 14 / 0\\118 / 4 / 0} & \shortstack[c]{15 / 6 / 9 / 0\\15 / 6 / 9 / 0\\15 / 6 / 9 / 0} & \shortstack[c]{0.62 / 3.19 / 0.162\\0.62 / 3.19 / 0.162\\0.62 / 3.19 / 0.162} \\
GPT-5.6 Terra medium & \shortstack[c]{9{,}610 / 26\\9{,}610 / 26\\9{,}610 / 26} & \shortstack[c]{0.176 / 19.80\\0.152 / 20.82\\0.177 / 19.44} & \shortstack[c]{27.71\\29.45\\30.70} & \shortstack[c]{141 / 1 / 0\\163 / 0 / 0\\119 / 0 / 0} & \shortstack[c]{15 / 6 / 9 / 0\\15 / 6 / 9 / 0\\15 / 6 / 9 / 0} & \shortstack[c]{0.62 / 3.19 / 0.162\\0.62 / 3.19 / 0.162\\0.62 / 3.19 / 0.162} \\
GPT-5.6 Luna medium & \shortstack[c]{9{,}610 / 26\\9{,}610 / 26\\9{,}610 / 26} & \shortstack[c]{0.131 / 20.90\\0.143 / 20.88\\0.127 / 20.31} & \shortstack[c]{27.63\\28.32\\24.92} & \shortstack[c]{140 / 5 / 0\\162 / 0 / 0\\143 / 0 / 0} & \shortstack[c]{15 / 6 / 9 / 0\\15 / 6 / 9 / 0\\15 / 6 / 9 / 0} & \shortstack[c]{0.62 / 3.19 / 0.162\\0.62 / 3.19 / 0.162\\0.62 / 3.19 / 0.162} \\
GPT-5.6 Luna high & \shortstack[c]{9{,}610 / 26\\9{,}610 / 26\\9{,}610 / 26} & \shortstack[c]{0.177 / 34.03\\0.144 / 20.34\\0.142 / 22.05} & \shortstack[c]{37.07\\28.20\\32.92} & \shortstack[c]{168 / 2 / 0\\139 / 0 / 0\\163 / 1 / 0} & \shortstack[c]{15 / 6 / 9 / 0\\15 / 6 / 9 / 0\\15 / 6 / 9 / 0} & \shortstack[c]{0.62 / 3.19 / 0.162\\0.62 / 3.19 / 0.162\\0.62 / 3.19 / 0.162} \\
GPT-5.6 Luna extra high & \shortstack[c]{9{,}610 / 26\\9{,}610 / 26\\9{,}610 / 26} & \shortstack[c]{0.173 / 33.43\\0.163 / 21.60\\0.163 / 20.45} & \shortstack[c]{36.31\\29.68\\27.55} & \shortstack[c]{166 / 1 / 0\\165 / 0 / 0\\140 / 2 / 0} & \shortstack[c]{15 / 6 / 9 / 0\\15 / 6 / 9 / 0\\15 / 6 / 9 / 0} & \shortstack[c]{0.62 / 3.19 / 0.162\\0.62 / 3.19 / 0.162\\0.62 / 3.19 / 0.162} \\
\bottomrule
\end{tabular}}
\end{table}

\section{Discussion}

\texttt{QuakeMind} integrates established seismological algorithms into an SI-agent framework, thereby reducing the effort required for routine seismic-data processing. Using USGS event-catalog downloading and waveform-derived catalog generation as representative examples, we demonstrate that users can execute multi-stage workflows through natural-language prompts without writing custom code. The waveform-derived catalog workflow combines \texttt{SeisBench} for phase picking; \texttt{PyOcto} or \texttt{GaMMA} for phase association; \texttt{NonLinLoc} for event location; \texttt{SourceSpec} for magnitude estimation; \texttt{ObsPy} for waveform and metadata handling; and \texttt{GMT} for map generation. These tools span multiple software ecosystems: \texttt{SeisBench}, \texttt{PyOcto}, \texttt{GaMMA}, \texttt{SourceSpec}, and \texttt{ObsPy} are primarily Python-based packages, whereas \texttt{NonLinLoc} and \texttt{GMT} are predominantly compiled software. Through an MCP server, Python wrappers, and workflow-specific Skills, \texttt{QuakeMind} integrates these heterogeneous components into a standardized, end-to-end processing environment. Although this paper focuses primarily on the catalog-building workflow, \texttt{QuakeMind} also includes focal-mechanism and ground-motion-intensity workflows. Their detailed evaluation will be presented in future work. Additional workflows and tools, including seismic-simulation and discrimination capabilities, are under development. 

A central advantage of this design is that it separates workflow orchestration from the underlying scientific algorithms. \texttt{QuakeMind} is not intended to prescribe a universally optimal phase picker, associator, locator, or magnitude-estimation method. Instead, it provides a structured environment in which established methods can be executed, documented, inspected, and compared. The PhaseNet--EQTransformer comparison illustrates this capability: a single follow-up natural-language request substituted one workflow component, reused the previously downloaded waveforms and station metadata, and produced a directly comparable catalog. In this example, PhaseNet generated about 24 times as many picks as EQTransformer and retained more than twice as many events, whereas EQTransformer showed higher agreement with the USGS reference catalog; both pickers recovered all six reference events. Because the USGS catalog is incomplete for small events, these differences primarily reflect picker sensitivity at the chosen probability threshold rather than detection accuracy. The comparison should therefore be interpreted as a demonstration of workflow interoperability and interactive analysis, not as a benchmark of picker performance. Rigorous comparisons of catalog completeness, false-detection rates, location uncertainty, and magnitude accuracy require region-specific reference datasets, threshold sensitivity tests, and independent expert validation.

The duration-scaling experiments indicate that \texttt{QuakeMind} can support nontrivial end-to-end catalog-generation workflows without proportionate growth in model-context usage. Over the tested range, token consumption grew far more slowly than waveform volume (Figure~\ref{fig_token}); between the 1-hour and 24-hour requests, tokens increased by about one third (from $101{,}124$ to $131{,}225$) despite an approximately 24-fold increase in waveform volume. This behavior is consistent with \texttt{QuakeMind}'s file-based design: the AI agent coordinates processing through structured tool inputs, output paths, and metadata rather than ingesting raw waveform data. Token consumption is therefore governed mainly by workflow planning, tool invocation, validation, and reporting, not by file size. The same fixed orchestration costs explain why total runtime also scaled sublinearly with data volume.

The sublinear scaling of aggregate runtime should not be interpreted to mean that all workflow components scale sublinearly with data volume. Instead, the workflow includes a mixture of fixed-cost, continuous-data-dependent, and event-dependent processing stages. Waveform downloading was the principal bottleneck in the 24-hour experiment, requiring \(597.5 \pm 91.8\) s on average. Continuous data download time increased from \(13\) s for 1 hour of data to \(598\) s for 24 hours, a factor of \(45\), exceeding the increase in waveform volume. This result suggests that remote waveform retrieval depends not only on transferred data volume, but also on file partitioning, station-level request overhead, network conditions, remote-service performance, and connection setup. Improving waveform access through batched or parallel retrieval, local data mirrors, caching, resumable downloads, and prioritization of high-value stations may therefore provide the largest reduction in execution time for long-duration workflows.

Phase picking also scaled approximately linearly with the duration of continuous data, increasing from \(4\) s for 1 hour to \(89\) s for 24 hours, or by a factor of approximately (24). This behavior is expected because picker inference depends directly on the amount of waveform data processed. Nevertheless, phase picking remained a smaller contributor to total runtime than waveform downloading and, in the 24-hour example, local-magnitude estimation. Its relative importance may increase as data-access performance improves, as station density grows, or when more computationally demanding neural-network models are used. The benchmark therefore indicates that the current workflow is practical for the tested data volumes, while also identifying phase-picking efficiency as an important consideration for larger-scale deployments.

Downstream event-centered processing represents a second performance regime. The number of candidate events increased from 3 for the 1-hour case to 12 for the 5-hour case and 26 for the 24-hour case. Over the same range, relocation time increased from \(4\) s to \(10\) s, whereas local-magnitude estimation increased from \(75\) s to \(171\) s. These trends are more closely related to the number, quality, and spatial distribution of detected events than to the duration of continuous waveform data alone. At 24 hours, local-magnitude estimation was the second-largest of the selected runtime components after continuous-waveform downloading, although the accumulated event-centered waveform download time (\(566\) s across workers) exceeded local-magnitude estimation and approached the continuous-download time. Thus, future optimization should address both continuous-data stages, including waveform retrieval and phase picking, and event-dependent refinement stages, such as waveform-window extraction, relocation, and magnitude estimation.

The selected scientific-processing tools do not account for the entire end-to-end runtime. For the 24-hour experiment, the mean durations of waveform downloading, phase picking, association, relocation, and magnitude estimation summed to approximately \(871\) s, whereas the mean total workflow duration was \(1{,}417\) s. Event-centered waveform downloading accumulated a mean of \(566\) s across the four parallel workers; because these downloads run concurrently, their accumulated time is not additive to the wall-clock total. The remaining difference includes other processing stages, such as station discovery, reference-catalog retrieval, figure and report generation, artifact validation, file-system operations, SI-agent/tool communication, and workflow coordination. This distinction is important because \texttt{QuakeMind} is designed as an end-to-end orchestration framework rather than simply as a wrapper around individual seismological algorithms. Future profiling should distinguish active computation, network wait time, agent--tool communication, validation, and report-generation overhead to provide a more complete characterization of workflow performance.

The repeated experiments also show that runtimes should be interpreted as representative benchmark measurements rather than deterministic guarantees. End-to-end runtime variability was substantial, with standard deviations of \(47\) s, \(29\) s, and \(141\) s for the 1-, 5-, and 24-hour cases, respectively. \texttt{QuakeMind}'s logging of input parameters, output artifacts, tool invocations, and execution times is therefore important not only for reproducibility but also for diagnosing operational variability and identifying failed or slow processing stages.

The present benchmarks demonstrate practical performance for one spatial region and durations of up to 24 hours. The duration-scaling experiment is based on five repeated executions per duration and a single SI-model and effort-level configuration, and the agent--model comparison is based on three repeated executions per configuration. In the agent--model comparison, all agents processed the same locally stored station metadata and continuous waveforms, so that experiment evaluates agent behavior during event-centered waveform retrieval only, not during continuous-data download or recovery from unavailable remote services. Because every configuration produced identical catalogs, the comparison also cannot distinguish the scientific quality of different agents; it shows only that the workflow constrains the scientific outcome when tool defaults are used. These benchmarks do not establish universal scaling behavior across different station densities, network providers, tectonic environments, hardware platforms, seismicity rates, or algorithm selections. Future evaluations should examine multi-day and multi-week requests, dense and sparse networks, CPU and GPU configurations, alternative phase pickers and association methods, high-rate aftershock sequences, and conditions involving unavailable services or failed tool calls. Such tests should evaluate not only runtime and token consumption, but also workflow-success rates, recovery behavior, catalog quality, location uncertainty, magnitude accuracy, and sensitivity to user-selected parameters.

The five-configuration benchmark shows why scientific performance and operational efficiency should be evaluated separately. All configurations produced the same catalog and the same validation metrics, yet they differed in token consumption, tool-call count, recovered failures, and session time (Table~\ref{tab:agents_run_comparison}). Claude Sonnet 4.6 used the most tokens and had the most retried failures, whereas GPT-5.6 Luna at medium effort used the fewest tokens and had the shortest mean session time. Raising the reasoning effort of Luna from medium to high or extra high did not change the catalog, but it increased the mean number of tool calls and, partly through slower event-waveform downloads in one run of each setting, the mean session time. Comparable scientific outcomes can therefore be reached at different computational and orchestration costs. Evaluations of agent-driven seismic analysis should report workflow reliability, resource efficiency, and reproducibility alongside conventional catalog metrics.

The benchmark also illustrates the distinction between a fixed workflow Skill and a fully parameter-locked scientific experiment. Identical catalogs should not be taken to mean that agent decisions cannot affect results. Parameters left unspecified by a Skill, such as the extraction window, remain a potential source of variability if an agent overrides a default, and different agents or prompts may do so. Such choices could change the number of retained event candidates and the associated validation metrics. \texttt{QuakeMind} therefore records parameter selections and per-event catalog validation metrics, rather than only final catalog counts, so that any deviation can be identified and attributed.

\section{Conclusion}
We developed \texttt{QuakeMind}, an extensible agentic framework that enables SI agents to perform end-to-end seismic-data analysis using natural-language instructions. \texttt{QuakeMind} combines workflow-specific Skills with an MCP server that provides structured access to established seismological software and can be extended with customized tools. This architecture allows heterogeneous tools implemented in different programming languages and software environments to be used within standardized, traceable, and reusable workflows.

The examples presented here demonstrate that \texttt{QuakeMind} can support both straightforward catalog retrieval and substantially more complex waveform-derived catalog generation. From a simple prompt, the system can discover stations, retrieve continuous waveforms, detect phase arrivals, associate and relocate events, estimate magnitudes, compare results with a reference catalog, and generate publication-quality figures and an HTML report. The standardized run-directory structure, intermediate products, parameter logs, validation records, and machine-readable manifests enable users to inspect each processing stage and preserve workflow provenance.

The catalog-generation examples and performance experiments demonstrate that \texttt{QuakeMind} can coordinate multi-stage waveform-derived catalog workflows over time windows ranging from minutes to one day. The five-configuration agent benchmark further shows that multiple agent--model configurations can recover the same reference events from local waveforms and produce identical catalogs and validation metrics, while differing in token use, tool-call behavior, recovered failures, and session time. These results motivate evaluating agentic scientific workflows using both operational measures and physics-based output metrics. \texttt{QuakeMind} inherits the assumptions, limitations, parameter choices, and data dependencies of its underlying tools and models. Improvements to the underlying tools and models can be incorporated directly into \texttt{QuakeMind} workflows.

\texttt{QuakeMind} does not replace scientific judgment, algorithm selection, or independent validation. Rather, it reduces the number of manual steps and format conversions required to apply established seismic-processing methods and facilitates transparent comparison of alternative workflow components. Future development will expand the available workflows and tools, improve performance for larger data volumes and denser networks, strengthen fault tolerance and recovery, and support systematic benchmarking of catalog quality. By combining SI-agent orchestration with reproducible scientific software, \texttt{QuakeMind} provides a practical foundation for accessible, auditable, and extensible seismic-data analysis.

\section*{Software and Data Availability}
\texttt{QuakeMind} used the following software packages: \texttt{NumPy} version 1.26.4 \citep{van_der_walt_numpy_2011}; \texttt{Matplotlib} version 3.11.0 \citep{hunter_matplotlib_2007}; \texttt{GaMMA} version 1.2.17 \citep{zhu_earthquake_2022}; \texttt{PyOcto} version 0.2.2 \citep{munchmeyer_pyocto_2024}; \texttt{NonLinLoc} version 7.1.05 \citep{lomax_probabilistic_2000}; \texttt{GMT} version 6.7.0 \citep{wessel_generic_2019}; \texttt{SourceSpec} version 1.8 \citep{satriano_sourcespec_2022}; \texttt{ObsPy} version 1.5.2 \citep{krischer_obspy_2015, megies_obspy_2011, beyreuther_obspy_2010}; \texttt{FastMCP} version 4.0.5 \citep{fastmcp_4_0_5}; and \texttt{SeisBench} version 0.12.5 \citep{woollam_seisbenchtoolbox_2022}. Package versions may vary across operating systems and change as software is updated. The supplemental material contains a video (Video S1) showing screen recordings that demonstrate a user employing \texttt{QuakeMind} to generate a waveform-derived seismic catalog. The \texttt{QuakeMind} package will be released after institutional approval. \textbf{Use of AI tools.} The authors used SI-based agentic systems (OpenAI Codex/ChatGPT and Anthropic Claude) both as the subject of the experiments described in this paper and, in part, to assist with software development and to edit the language of the manuscript. All scientific content, analyses, results, and conclusions were reviewed, verified, and are the responsibility of the authors. No SI tool is listed as an author.

\section*{Acknowledgments}
The authors would like to acknowledge the US Department of Energy, National Nuclear Security Administration’s Office of Defense Nuclear Nonproliferation Research and Development for supporting this work. This work has been authored in part by UT-Battelle, LLC, under contract DE-AC05-00OR22725 with the US Department of Energy (DOE). The U.S. Government retains, and the publisher, by accepting the article for publication, acknowledges that the U.S. Government retains a nonexclusive, paid-up, irrevocable, worldwide license to publish or reproduce the published form of this manuscript, or allow others to do so, for U.S. Government purposes. The views and conclusions contained in this document are those of the authors and should not be interpreted as necessarily representing the official policies, either expressed or implied, of the U.S. Government. This research used resources of the Oak Ridge Leadership Computing Facility at ORNL, which is supported by the DOE Office of Science under Contract No. DE-AC05-00OR22725. DOE will provide public access to these results of federally sponsored research in accordance with the DOE Public Access Plan (http://energy.gov/downloads/doe-public-access-plan, last accessed September 2026). Seismic data were accessed from the NSF NGF data archive operated by EarthScope Consortium (NSF award 2435260). This research was performed in part under the auspices of the U.S. Department of Energy by the LLNL under Contract Number DE-AC52-07NA27344. This is LLNL Contribution Number LLNL-JRNL-2026680. The authors acknowledge helpful suggestions from Lisa Linville, Monica Maceira, Nathan Martindale, and Nidhi Parikh.

\bibliographystyle{plainnat}
\bibliography{references}

@string{mcp = {Methods in computational physics}}

@article{zhu_phasenet_2019,
	title = {{PhaseNet}: a deep-neural-network-based seismic arrival-time picking method},
	volume = {216},
	issn = {0956-540X},
	shorttitle = {{PhaseNet}},
	url = {https://doi.org/10.1093/gji/ggy423},
	doi = {10.1093/gji/ggy423},
	number = {1},
	urldate = {2023-01-25},
	journal = {Geophysical Journal International},
	author = {Zhu, Weiqiang and Beroza, Gregory C},
	month = jan,
	year = {2019},
	pages = {261--273},
}

@article{beyreuther_obspy_2010,
	title = {{ObsPy}: {A} {Python} {Toolbox} for {Seismology}},
	volume = {81},
	issn = {0895-0695},
	shorttitle = {{ObsPy}},
	url = {https://doi.org/10.1785/gssrl.81.3.530},
	doi = {10.1785/gssrl.81.3.530},
	number = {3},
	urldate = {2023-01-27},
	journal = {Seismological Research Letters},
	author = {Beyreuther, Moritz and Barsch, Robert and Krischer, Lion and Megies, Tobias and Behr, Yannik and Wassermann, Joachim},
	month = may,
	year = {2010},
	pages = {530--533},
}

@article{krischer_obspy_2015,
	title = {{ObsPy}: a bridge for seismology into the scientific {Python} ecosystem},
	volume = {8},
	issn = {1749-4699},
	shorttitle = {{ObsPy}},
	url = {https://dx.doi.org/10.1088/1749-4699/8/1/014003},
	doi = {10.1088/1749-4699/8/1/014003},
	language = {en},
	number = {1},
	urldate = {2023-01-27},
	journal = {Computational Science \& Discovery},
	publisher = {IOP Publishing},
	author = {Krischer, Lion and Megies, Tobias and Barsch, Robert and Beyreuther, Moritz and Lecocq, Thomas and Caudron, Corentin and Wassermann, Joachim},
	month = may,
	year = {2015},
	pages = {014003},
}

@article{wessel_generic_2019,
	title = {The {Generic} {Mapping} {Tools} {Version} 6},
	volume = {20},
	issn = {1525-2027},
	url = {https://onlinelibrary.wiley.com/doi/abs/10.1029/2019GC008515},
	doi = {10.1029/2019GC008515},
	language = {en},
	number = {11},
	urldate = {2023-01-27},
	journal = {Geochemistry, Geophysics, Geosystems},
	author = {Wessel, P. and Luis, J. F. and Uieda, L. and Scharroo, R. and Wobbe, F. and Smith, W. H. F. and Tian, D.},
	year = {2019},
	pages = {5556--5564},
}

@article{woollam_seisbenchtoolbox_2022,
	title = {{SeisBench}—{A} {Toolbox} for {Machine} {Learning} in {Seismology}},
	volume = {93},
	issn = {0895-0695},
	url = {https://doi.org/10.1785/0220210324},
	doi = {10.1785/0220210324},
	number = {3},
	urldate = {2023-10-31},
	journal = {Seismological Research Letters},
	author = {Woollam, Jack and Münchmeyer, Jannes and Tilmann, Frederik and Rietbrock, Andreas and Lange, Dietrich and Bornstein, Thomas and Diehl, Tobias and Giunchi, Carlo and Haslinger, Florian and Jozinović, Dario and Michelini, Alberto and Saul, Joachim and Soto, Hugo},
	month = mar,
	year = {2022},
	pages = {1695--1709},
}

@incollection{lomax_probabilistic_2000,
	address = {Dordrecht},
	title = {Probabilistic {Earthquake} {Location} in {3D} and {Layered} {Models}},
	isbn = {978-94-015-9536-0},
	url = {https://doi.org/10.1007/978-94-015-9536-0_5},
	doi = {10.1007/978-94-015-9536-0_5},
	language = {en},
	urldate = {2026-04-18},
	booktitle = {Advances in {Seismic} {Event} {Location}},
	publisher = {Springer Netherlands},
	author = {Lomax, Anthony and Virieux, Jean and Volant, Philippe and Berge-Thierry, Catherine},
	editor = {Thurber, Clifford H. and Rabinowitz, Nitzan},
	year = {2000},
	pages = {101--134},
}

@article{megies_obspy_2011,
	title = {{ObsPy} – {What} can it do for data centers and observatories?},
	volume = {54},
	copyright = {Copyright (c)},
	issn = {2037-416X},
	language = {en},
	number = {1},
	urldate = {2023-01-27},
	journal = {Annals of Geophysics},
	author = {Megies, Tobias and Beyreuther, Moritz and Barsch, Robert and Krischer, Lion and Wassermann, Joachim},
	month = apr,
	year = {2011},
	note = {Number: 1},
	pages = {47--58},
}

@article{zhu_earthquake_2022,
	title = {Earthquake {Phase} {Association} {Using} a {Bayesian} {Gaussian} {Mixture} {Model}},
	volume = {127},
	issn = {2169-9356},
	url = {https://onlinelibrary.wiley.com/doi/abs/10.1029/2021JB023249},
	doi = {10.1029/2021JB023249},
	language = {en},
	number = {5},
	urldate = {2023-01-25},
	journal = {Journal of Geophysical Research: Solid Earth},
	author = {Zhu, Weiqiang and McBrearty, Ian W. and Mousavi, S. Mostafa and Ellsworth, William L. and Beroza, Gregory C.},
	year = {2022},
	pages = {e2021JB023249},
}

@article{munchmeyer_pyocto_2024,
	title = {{PyOcto}: {A} high-throughput seismic phase associator},
	volume = {3},
	copyright = {Copyright (c) 2024 Jannes Münchmeyer},
	issn = {2816-9387},
	shorttitle = {{PyOcto}},
	url = {https://seismica.library.mcgill.ca/article/view/1130},
	doi = {10.26443/seismica.v3i1.1130},
	language = {en},
	number = {1},
	urldate = {2025-05-13},
	journal = {Seismica},
	author = {Münchmeyer, Jannes},
	month = jan,
	year = {2024},
	note = {Number: 1},
}

@article{van_der_walt_numpy_2011,
	title = {The {NumPy} {Array}: {A} {Structure} for {Efficient} {Numerical} {Computation}},
	volume = {13},
	issn = {1558-366X},
	shorttitle = {The {NumPy} {Array}},
	doi = {10.1109/MCSE.2011.37},
	number = {2},
	journal = {Computing in Science \& Engineering},
	author = {van der Walt, Stefan and Colbert, S. Chris and Varoquaux, Gael},
	month = mar,
	year = {2011},
	note = {Conference Name: Computing in Science \& Engineering},
	pages = {22--30},
}

@article{hunter_matplotlib_2007,
	title = {Matplotlib: {A} {2D} {Graphics} {Environment}},
	volume = {9},
	issn = {1521-9615},
	shorttitle = {Matplotlib},
	url = {https://www.computer.org/csdl/magazine/cs/2007/03/c3090/13rRUwbJD0A},
	doi = {10.1109/MCSE.2007.55},
	language = {English},
	number = {03},
	urldate = {2023-01-27},
	journal = {Computing in Science \& Engineering},
	publisher = {IEEE Computer Society},
	author = {Hunter, John D.},
	month = may,
	year = {2007},
	pages = {90--95},
}

@misc{satriano_sourcespec_2022,
	title = {{SourceSpec} – {Earthquake} source parameters from {P}- or {S}-wave displacement spectra},
	url = {https://zenodo.org/records/6954238},
	doi = {10.5281/zenodo.6954238},
	urldate = {2026-08-12},
	publisher = {Zenodo},
	author = {Satriano, Claudio},
	month = aug,
	year = {2022},
}

@article{mousavi_earthquake_2020,
	title = {Earthquake transformer—an attentive deep-learning model for simultaneous earthquake detection and phase picking},
	volume = {11},
	copyright = {2020 The Author(s)},
	issn = {2041-1723},
	url = {https://www.nature.com/articles/s41467-020-17591-w},
	doi = {10.1038/s41467-020-17591-w},
	language = {en},
	number = {1},
	urldate = {2023-01-25},
	journal = {Nature Communications},
	publisher = {Nature Publishing Group},
	author = {Mousavi, S. Mostafa and Ellsworth, William L. and Zhu, Weiqiang and Chuang, Lindsay Y. and Beroza, Gregory C.},
	month = aug,
	year = {2020},
	note = {Number: 1},
	pages = {3952},
}

@article{saad_eqcct_2023,
	title = {{EQCCT}: {A} {Production}-{Ready} {Earthquake} {Detection} and {Phase}-{Picking} {Method} {Using} the {Compact} {Convolutional} {Transformer}},
	volume = {61},
	issn = {1558-0644},
	shorttitle = {{EQCCT}},
	url = {https://ieeexplore.ieee.org/document/10264212},
	doi = {10.1109/TGRS.2023.3319440},
	urldate = {2026-09-09},
	journal = {IEEE Transactions on Geoscience and Remote Sensing},
	author = {Saad, Omar M. and Chen, Yunfeng and Siervo, Daniel and Zhang, Fangxue and Savvaidis, Alexandros and Huang, Guo-chin Dino and Igonin, Nadine and Fomel, Sergey and Chen, Yangkang},
	year = {2023},
	pages = {1--15},
}

@article{liu_rapid_2020,
	title = {Rapid {Characterization} of the {July} 2019 {Ridgecrest}, {California}, {Earthquake} {Sequence} {From} {Raw} {Seismic} {Data} {Using} {Machine}-{Learning} {Phase} {Picker}},
	volume = {47},
	issn = {1944-8007},
	url = {https://onlinelibrary.wiley.com/doi/abs/10.1029/2019GL086189},
	doi = {10.1029/2019GL086189},
	language = {en},
	number = {4},
	urldate = {2026-09-09},
	journal = {Geophysical Research Letters},
	author = {Liu, Min and Zhang, Miao and Zhu, Weiqiang and Ellsworth, William L. and Li, Hongyi},
	year = {2020},
	pages = {e2019GL086189},
}

@article{garcia_constructing_2026,
	title = {Constructing a {High}‐{Resolution} {Aftershock} {Catalog} for the 2017 {Mw} 8.2 {Tehuantepec} {Earthquake} {Sequence} {Using} a {Machine} {Learning}–{Based} {Workflow}},
	issn = {0895-0695},
	url = {https://doi.org/10.1785/0220260062},
	doi = {10.1785/0220260062},
	urldate = {2026-08-25},
	journal = {Seismological Research Letters},
	author = {Garcia, Marc A. and Velasco, Aaron A. and Chai, Chengping and Husker, Allen},
	month = jul,
	year = {2026},
}

@article{park_machine-learning-based_2020,
	title = {Machine-{Learning}-{Based} {Analysis} of the {Guy}-{Greenbrier}, {Arkansas} {Earthquakes}: {A} {Tale} of {Two} {Sequences}},
	volume = {47},
	issn = {1944-8007},
	shorttitle = {Machine-{Learning}-{Based} {Analysis} of the {Guy}-{Greenbrier}, {Arkansas} {Earthquakes}},
	url = {https://onlinelibrary.wiley.com/doi/abs/10.1029/2020GL087032},
	doi = {10.1029/2020GL087032},
	language = {en},
	number = {6},
	urldate = {2026-09-09},
	journal = {Geophysical Research Letters},
	author = {Park, Yongsoo and Mousavi, S. Mostafa and Zhu, Weiqiang and Ellsworth, William L. and Beroza, Gregory C.},
	year = {2020},
	pages = {e2020GL087032},
}

@article{neves_complex_2024,
	title = {Complex rupture dynamics of the extremely shallow {August} 2020 {M5}.1 {Sparta}, {North} {Carolina} earthquake},
	volume = {5},
	copyright = {2024 The Author(s)},
	issn = {2662-4435},
	url = {https://www.nature.com/articles/s43247-024-01316-8},
	doi = {10.1038/s43247-024-01316-8},
	language = {en},
	number = {1},
	urldate = {2026-09-09},
	journal = {Communications Earth \& Environment},
	publisher = {Nature Publishing Group},
	author = {Neves, Miguel and Chuang, Lindsay Y. and Li, Wei and Peng, Zhigang and Figueiredo, Paula M. and Ni, Sidao},
	month = mar,
	year = {2024},
	pages = {163},
}

@article{chai_using_2020,
	title = {Using a {Deep} {Neural} {Network} and {Transfer} {Learning} to {Bridge} {Scales} for {Seismic} {Phase} {Picking}},
	volume = {47},
	copyright = {All rights reserved},
	issn = {1944-8007},
	url = {https://onlinelibrary.wiley.com/doi/abs/10.1029/2020GL088651},
	doi = {10.1029/2020GL088651},
	language = {en},
	number = {16},
	urldate = {2023-01-06},
	journal = {Geophysical Research Letters},
	author = {Chai, Chengping and Maceira, Monica and Santos-Villalobos, Hector J. and Venkatakrishnan, Singanallur V. and Schoenball, Martin and Zhu, Weiqiang and Beroza, Gregory C. and Thurber, Clifford and Team, EGS Collab},
	year = {2020},
	note = {\_eprint: https://onlinelibrary.wiley.com/doi/pdf/10.1029/2020GL088651},
	pages = {e2020GL088651},
}

@article{chen_near_2024,
	title = {Near {Real}-{Time} {Earthquake} {Monitoring} in {Texas} {Using} the {Highly} {Precise} {Deep} {Learning} {Phase} {Picker}},
	volume = {11},
	copyright = {© 2024. The Author(s).},
	issn = {2333-5084},
	url = {https://onlinelibrary.wiley.com/doi/abs/10.1029/2024EA003890},
	doi = {10.1029/2024EA003890},
	language = {en},
	number = {10},
	urldate = {2026-09-09},
	journal = {Earth and Space Science},
	author = {Chen, Yangkang and Savvaidis, Alexandros and Siervo, Daniel and Huang, Dino and Saad, Omar M.},
	year = {2024},
	pages = {e2024EA003890},
}

@article{zhu_ustc-pickers_2023,
	title = {{USTC}-{Pickers}: a {Unified} {Set} of seismic phase pickers {Transfer} learned for {China}},
	volume = {36},
	issn = {1674-4519},
	shorttitle = {{USTC}-{Pickers}},
	url = {https://www.sciencedirect.com/science/article/pii/S1674451923000162},
	doi = {10.1016/j.eqs.2023.03.001},
	number = {2},
	urldate = {2026-09-09},
	journal = {Earthquake Science},
	author = {Zhu, Jun and Li, Zefeng and Fang, Lihua},
	month = apr,
	year = {2023},
	pages = {95--112},
}

@article{niksejel_obstransformer_2024,
	title = {{OBSTransformer}: a deep-learning seismic phase picker for {OBS} data using automated labelling and transfer learning},
	volume = {237},
	issn = {1365-246X},
	shorttitle = {{OBSTransformer}},
	url = {https://doi.org/10.1093/gji/ggae049},
	doi = {10.1093/gji/ggae049},
	number = {1},
	urldate = {2026-09-09},
	journal = {Geophysical Journal International},
	author = {Niksejel, Alireza and Zhang, Miao},
	month = apr,
	year = {2024},
	pages = {485--505},
}

@article{zhu_quakeflow_2023,
	title = {{QuakeFlow}: a scalable machine-learning-based earthquake monitoring workflow with cloud computing},
	volume = {232},
	issn = {0956-540X},
	shorttitle = {{QuakeFlow}},
	url = {https://doi.org/10.1093/gji/ggac355},
	doi = {10.1093/gji/ggac355},
	number = {1},
	urldate = {2025-02-17},
	journal = {Geophysical Journal International},
	author = {Zhu, Weiqiang and Hou, Alvin Brian and Yang, Robert and Datta, Avoy and Mousavi, S Mostafa and Ellsworth, William L and Beroza, Gregory C},
	month = jan,
	year = {2023},
	pages = {684--693},
}

@article{chatterjee_deep_2025,
  title = {A {Deep} {Learning}-{Aided} {Workflow} for {Decoding} the {Stress} {Regime} of {Southern} {Nevada}},
  volume = {96},
  issn = {0895-0695},
  url = {https://doi.org/10.1785/0220240443},
  doi = {10.1785/0220240443},
  number = {4},
  journal = {Seismological Research Letters},
  author = {Chatterjee, Avigyan and Pennington, Colin N. and Trugman, Daniel T. and Walter, William R.},
  month = jul,
  year = {2025},
  pages = {2418--2430}
}

@article{skoumal_skhash_2024,
    author = {Skoumal, Robert J. and Hardebeck, Jeanne L. and Shearer, Peter M.},
    title = {SKHASH: A Python Package for Computing Earthquake Focal Mechanisms},
    journal = {Seismological Research Letters},
    volume = {95},
    number = {4},
    pages = {2519-2526},
    year = {2024},
    month = {04},
    issn = {0895-0695},
    doi = {10.1785/0220230329},
    url = {https://doi.org/10.1785/0220230329},
    eprint = {https://pubs.geoscienceworld.org/ssa/srl/article-pdf/95/4/2519/6525037/srl-2023329.1.pdf},
}

@article{thompson2024automated-ae8, 
  year     = {2024}, 
  title    = {Automated, Near Real-Time Ground-Motion Processing at the U.S. Geological Survey}, 
  author   = {Thompson, Eric M and Hearne, Mike and Aagaard, Brad T and Rekoske, John M and Worden, C Bruce and Moschetti, Morgan P and Hunsinger, Heather E and Ferragut, Gabriel C and Parker, Grace A and Smith, James A and Smith, Kyle K and Kottke, Albert R}, 
  journal  = {Seismological Research Letters}, 
  issn     = {0895-0695}, 
  doi      = {10.1785/0220240021}, 
  pages    = {538--553}, 
  number   = {1}, 
  volume   = {96}
}

@software{fastmcp_4_0_5,
  author  = {Lowin, Jeremiah and Nowack, Nate},
  title   = {FastMCP: The Fast, Pythonic Way to Build MCP Servers and Clients},
  version = {4.0.5},
  year    = {2026},
  month   = sep,
  url     = {https://github.com/PrefectHQ/fastmcp},
  note    = {Version 4.0.5}
}

@article{mousavi_gemini_2025,
	title = {Gemini and physical world: large language models can estimate the intensity of earthquake shaking from multimodal social media posts},
	volume = {240},
	issn = {1365-246X},
	shorttitle = {Gemini and physical world},
	url = {https://doi.org/10.1093/gji/ggae436},
	doi = {10.1093/gji/ggae436},
	number = {2},
	urldate = {2026-09-24},
	journal = {Geophysical Journal International},
	author = {Mousavi, S Mostafa and Stogaitis, Marc and Gadh, Tajinder and Allen, Richard M and Barski, Alexei and Bosch, Robert and Robertson, Patrick and Cho, Youngmin and Thiruverahan, Nivetha and Raj, Aman},
	month = feb,
	year = {2025},
	pages = {1281--1294},
}

@article{vemula_llm-agent_2026,
	title = {An {LLM}-agent interface for end-to-end probabilistic seismic hazard and risk analysis},
	copyright = {2026 The Author(s)},
	issn = {2948-2100},
	url = {https://www.nature.com/articles/s44304-026-00262-z},
	doi = {10.1038/s44304-026-00262-z},
	language = {en},
	urldate = {2026-09-24},
	journal = {npj Natural Hazards},
	publisher = {Nature Publishing Group},
	author = {Vemula, Sreenath and Jehel, Pierre and Cotton, Fabrice and Gatti, Filippo},
	month = aug,
	year = {2026},
}

@misc{ren_seismology_2025,
	title = {Seismology modeling agent: {A} smart assistant for geophysical researchers},
	shorttitle = {Seismology modeling agent},
	url = {http://arxiv.org/abs/2512.14429},
	doi = {10.48550/arXiv.2512.14429},
	urldate = {2026-09-24},
	publisher = {arXiv},
	author = {Ren, Yukun and Yu, Siwei and Chen, Kai and Ma, Jianwei},
	month = dec,
	year = {2025},
	note = {arXiv:2512.14429 [cs.AI]},
}

@misc{xu_seisevo_2026,
	title = {{SeisEvo}: {Evolution} of {Seismic} {Data} {Reconstruction} {Algorithms} by {Agents}},
	shorttitle = {{SeisEvo}},
	url = {http://arxiv.org/abs/2608.18272},
	doi = {10.48550/arXiv.2608.18272},
	urldate = {2026-09-24},
	publisher = {arXiv},
	author = {Xu, Yingjie and Yu, Siwei and Ma, Jianwei},
	month = aug,
	year = {2026},
	note = {arXiv:2608.18272 [physics.geo-ph]},
}

@misc{liu_trace_2026,
	title = {{TRACE}: {A} {Multi}-{Agent} {System} for {Autonomous} {Physical} {Reasoning} for {Seismology}},
	shorttitle = {{TRACE}},
	url = {http://arxiv.org/abs/2603.21152},
	doi = {10.48550/arXiv.2603.21152},
	urldate = {2026-09-24},
	publisher = {arXiv},
	author = {Liu, Feng and Xu, Jian and Cui, Xin and Wang, Xinghao and Guo, Zijie and Wang, Jiong and Mousavi, S. Mostafa and Gu, Xinyu and Chen, Hao and Fei, Ben and Fang, Lihua and Ling, Fenghua and Li, Zefeng and Bai, Lei},
	month = mar,
	year = {2026},
	note = {arXiv:2603.21152 [physics.geo-ph]},
}

@misc{hill_tremors_2026,
	title = {{TREMORS}: {An} {Agentic} {Assistant} for {Multi}-{Datacenter} {Seismic} {Data} {Acquisition}},
	shorttitle = {{TREMORS}},
	url = {http://arxiv.org/abs/2609.01777},
	doi = {10.48550/arXiv.2609.01777},
	urldate = {2026-09-24},
	publisher = {arXiv},
	author = {Hill, Ryley G. and Alfaro-Diaz, Richard and MacCarthy, Jonathan and Kintner, Jonas A. and Johnson, Christopher W.},
	month = sep,
	year = {2026},
	note = {arXiv:2609.01777 [physics.geo-ph]
version: 1},
}

@techreport{klein_users_2002,
	type = {{USGS} {Numbered} {Series}},
	title = {User's guide to {HYPOINVERSE}-2000, a {Fortran} program to solve for earthquake locations and magnitudes},
	url = {http://pubs.er.usgs.gov/publication/ofr02171},
	doi = {10.3133/ofr02171},
	number = {2002-171},
	urldate = {2023-02-01},
	institution = {U.S. Geological Survey},
	author = {Klein, Fred W.},
	year = {2002},
	pages = {123},
}

@article{waldhauser_double-difference_2000,
	title = {A {Double}-{Difference} {Earthquake} {Location} {Algorithm}: {Method} and {Application} to the {Northern} {Hayward} {Fault}, {California}},
	volume = {90},
	issn = {0037-1106},
	shorttitle = {A {Double}-{Difference} {Earthquake} {Location} {Algorithm}},
	url = {https://doi.org/10.1785/0120000006},
	doi = {10.1785/0120000006},
	number = {6},
	urldate = {2023-02-02},
	journal = {Bulletin of the Seismological Society of America},
	author = {Waldhauser, Felix and Ellsworth, William L.},
	month = dec,
	year = {2000},
	pages = {1353--1368},
}

@article{herrmann_computer_2013,
	title = {Computer {Programs} in {Seismology}: {An} {Evolving} {Tool} for {Instruction} and {Research}},
	volume = {84},
	issn = {0895-0695},
	shorttitle = {Computer {Programs} in {Seismology}},
	url = {https://doi.org/10.1785/0220110096},
	doi = {10.1785/0220110096},
	number = {6},
	urldate = {2023-01-27},
	journal = {Seismological Research Letters},
	author = {Herrmann, Robert B.},
	month = nov,
	year = {2013},
	pages = {1081--1088},
}

@misc{anthropic_mcp_2024,
  author = {{Anthropic}},
  title  = {Model Context Protocol Specification},
  year   = {2024},
  url    = {https://modelcontextprotocol.io}
}

\end{document}